\documentclass[letterpaper,twocolumn,10pt]{article}
\usepackage{usenix}

\usepackage{inconsolata}

\usepackage[linesnumbered,ruled,vlined,noend]{algorithm2e}

\usepackage{amssymb,amsmath,amsthm}
\usepackage{balance}
\usepackage{booktabs}
\usepackage{caption}
\usepackage{colortbl}
\usepackage{cprotect}
\usepackage{enumitem}
\usepackage{float}
\usepackage{listings}
\usepackage{makecell}
\usepackage{microtype}
\usepackage{multirow}
\usepackage{soul}
\usepackage{subcaption}
\usepackage{url}
\usepackage{xcolor}
\usepackage{xspace}
\usepackage{cleveref}
\usepackage{tikz}
\usetikzlibrary{shapes.geometric}
\usepackage{pgfplots}
\usepgfplotslibrary{statistics}
\pgfplotsset{compat=newest}
\usepackage{sepnum}
\usepackage[normalem]{ulem}
\usepackage{etoolbox}
\usepackage{xstring}
\usepackage{mathpartir}
\usepackage{stmaryrd}

\definecolor{ColorLstHighlight}{RGB}{209,214,250}
\definecolor{ColorCodeBackground}{RGB}{250,250,250}
\definecolor{ColorCodeKeyword}{RGB}{0,0,255}
\definecolor{ColorCodeComment}{rgb}{0,0.6,0}
\definecolor{ColorCodeString}{rgb}{0.58,0,0.82}
\definecolor{ColorCodeNumber}{rgb}{0.5,0.5,0.5}
\definecolor{ColorAlgoKeyword}{RGB}{0,0,255}
\definecolor{ColorAlgoComment}{rgb}{0,0.6,0}
\definecolor{ColorAlgoNumber}{rgb}{0.5,0.5,0.5}
\definecolor{ColorDiffAddition}{rgb}{0,0.6,0}
\definecolor{ColorDiffDeletion}{RGB}{255,25,36}

\setlist[itemize]{leftmargin=1.5em,nosep}
\setlist[enumerate]{leftmargin=1.5em,nosep}

\newcommand{\codefontsize}{\defaultcodefontsize}
\lstdefinestyle{defaultlststyle}{
  backgroundcolor=\color{ColorCodeBackground},
  basicstyle=\ttfamily\codefontsize,
  keywordstyle=\color{ColorCodeKeyword}\bf\ttfamily,
  commentstyle=\color{ColorCodeComment},
  numberstyle=\tiny\color{ColorCodeNumber},
  stringstyle=\color{ColorCodeString},
  lineskip=-1pt,
  breakatwhitespace=false,
  columns=fullflexible,
  keepspaces=true,
  showspaces=false,
  showstringspaces=false,
  breaklines=true,
  breakatwhitespace=true,
  captionpos=b,
  numbers=left,
  numbersep=4pt,
  xleftmargin=0pt,
  frame=tb,
  framerule=0.5pt,
  basewidth=0.5em,
  escapechar=§,
  escapeinside={(*}{*)},
  showtabs=false,
  tabsize=2
}
\newcommand{\code}[1]{\texttt{\smaller[0.5]{#1}}}
\newcommand{\lstcode}[1]{\lstinline[basicstyle=\ttfamily\small]|#1|}

\usepackage{lstlinebgrd}
\usepackage{pgffor}

\newcommand{\highlightmultilines}[1]{%
  \lstset{linebackgroundcolor={%
    \xdef\lstHL{\noexpand\color{ColorCodeBackground}}%
    \foreach \x in {#1}{%
      \IfBeginWith{\x}{-}{%
        \ifnum\value{lstnumber}=-\x\relax
          \xdef\lstHL{\noexpand\color{ColorDiffDeletion!12!white}}%
        \fi
      }{%
        \IfBeginWith{\x}{+}{%
          \ifnum\value{lstnumber}=\x\relax
            \xdef\lstHL{\noexpand\color{ColorDiffAddition!12!white}}%
          \fi
        }{%
          \ifnum\value{lstnumber}=\x\relax
            \xdef\lstHL{\noexpand\color{ColorCodeKeyword!8!white}}%
          \fi
        }%
      }%
    }%
    \lstHL
  }}%
}

\newtheoremstyle{mydefinitionstyle}
  {10pt}
  {10pt}
  {\normalfont}
  {1em}
  {\bf}
  {.}
  {.5em}
  {}

\theoremstyle{mydefinitionstyle}

\newcommand{\mymid}{\hspace{.25em}\mid\hspace{.25em}}
\newcommand{\mymodels}{\mathrel{\vcenter{\hbox{\scalebox{0.7}{$\models$}}}}}
\newcommand{\myvdash}{\mathrel{\raisebox{-0.2ex}{$\vdash$}}}

\newcommand{\defaultalgofontsize}{\footnotesize}

\newcommand{\algocomm}[1]{\tcp*[r]{#1}}
\newcommand{\algocomminline}[1]{\tcp*[f]{#1}}

\newenvironment{myalgorithm}[1][tb]{
\begin{algorithm}[#1]
  \defaultalgofontsize

  \DontPrintSemicolon

  \SetNoFillComment
  \SetNlSty{text}{}{}
  \SetKwSty{defaultalgokeywordstyle}
  \SetFuncSty{defaultalgofuncstyle}
  \SetCommentSty{defaultalgocommstyle}
  \SetAlgoNlRelativeSize{-3}
  \SetInd{.5em}{.5em}

  \SetKw{continue}{continue}
  \SetKwProg{Procedure}{procedure}{}{}
  \SetKwProg{Function}{function}{}{}
}{
\end{algorithm}
}



\newbool{ShowAppendix}

\newcommand{\smalltitle}[1]{\smallskip\noindent\textbf{#1}. }
\newcommand{\smallsmalltitle}[1]{\smallskip\noindent\emph{>> #1}. }
\newcommand{\commanum}[1]{\sepnum{.}{,}{}{#1}}
\newcommand{\etal}{et al.\xspace}
\newcommand{\eg}{\textit{e.g.}}
\newcommand{\ie}{\textit{i.e.}}

\newcommand{\smallurl}[1]{{\smaller[0.5]{\url{#1}}}}

\DeclareRobustCommand{\blackcircled}[1]{\tikz[baseline=(char.base)]{
    \node[shape=circle,draw,inner sep=1pt,fill=black,text=white] (char) {\footnotesize #1};}}

\newcommand{\itvframework}{ITV\xspace}
\newcommand{\toolname}[1]{\texttt{#1}\xspace}
\newcommand{\alivepp}{\toolname{revive}}
\newcommand{\seqcheck}{\toolname{seqchk}}
\newcommand{\alive}{\toolname{alive2}}
\newcommand{\destiva}{\toolname{destiva}}
\newcommand{\alivepprewrite}{$\alivepp^\texttt{r}$\xspace}
\newcommand{\aliveppdecomp}{$\alivepp^\texttt{d}$\xspace}

\lstdefinelanguage{llvm}{
  morekeywords={label,define,declare,i1,i8,i32,i64,iN,double,void,
    true,false,poison,undef,ret,br,indirectbr,call,tail,
    add,sub,mul,sdiv,udiv,shl,lshr,ashr,and,or,xor,trunc,zext,sext,
    icmp,eq,ne,slt,sgt,sge,ult,ugt,uge,
    store,load,alloca,getelementptr,phi,select,freeze,
    bitcast,shufflevector,insertelement,zeroinitializer,
    noundef,nonnull,inbounds,nuw,nsw,disjoint,ptr,align,mustprogress,
    readonly,range,initializes,memory,willreturn,captures,none,zeroext,
    external,hidden,global,@llvm,assume,
    @src,@tgt,@h,@Sp,@Sq,@Tp,@Tq,
    @@check,@@rewrite,@@transact,@@interpose,@@cut,@@induct,@@unfold,@@case,@@revert},
  sensitive=true,
  morecomment=[l]{;}}
\newcommand{\refby}{\mathrel{\sqsupseteq}\xspace}

\newcommand{\refbyp}[1]{\mathrel{\sqsupseteq_{#1}}}

\newcommand{\itvtactic}[1]{\lstcode{@@#1}}
\newcommand{\itvplaintactic}[1]{\code{@@#1}}
\newcommand{\itvtacticrule}[1]{\textsc{#1}}

\definecolor{ColorTableBackground}{RGB}{231,244,240}
\newcommand{\nAcyclic}{7{,}605}
\newcommand{\nHard}{3{,}040}
\newcommand{\nLoops}{2{,}858}
\newcommand{\nCases}{5{,}898}
\newcommand{\nTotal}{10{,}463}
\newcommand{\nPrograms}{10}
\newcommand{\AliveMinUnverifiedPct}{62.8}
\newcommand{\AliveTenVerified}{156}
\newcommand{\DestivaVerified}{616}
\newcommand{\DestivaRefuted}{53}
\newcommand{\SimpleHardVerified}{941}
\newcommand{\SimpleLoopVerified}{118}
\newcommand{\AliveTenPct}{5.1}
\newcommand{\DestivaPct}{20.3}
\newcommand{\SimpleHardPct}{31.0}
\newcommand{\SimpleLoopPct}{4.1}
\newcommand{\SimpleVerified}{1{,}059}
\newcommand{\SimpleVerifiedPct}{18.0}
\newcommand{\SimpleRefuted}{2}
\newcommand{\SimpleOutOfTime}{4{,}024}
\newcommand{\SimpleOutOfTimePct}{68.2}
\newcommand{\SimpleHardOutOfTime}{1{,}736}
\newcommand{\SimpleLoopOutOfTime}{2{,}288}
\newcommand{\SimpleOutOfSearch}{194}
\newcommand{\SimpleOutOfSearchPct}{3.3}
\newcommand{\SimpleHardOutOfSearch}{123}
\newcommand{\SimpleLoopOutOfSearch}{71}
\newcommand{\SimpleOutOfScope}{8}
\newcommand{\SimpleOutOfScopePct}{0.1}
\newcommand{\SimpleHardOutOfScope}{1}
\newcommand{\SimpleLoopOutOfScope}{7}
\newcommand{\SimpleOutOfSupport}{611}
\newcommand{\SimpleOutOfSupportPct}{10.4}
\newcommand{\SimpleHardOutOfSupport}{237}
\newcommand{\SimpleLoopOutOfSupport}{374}
\newcommand{\HardVerifiedAny}{1{,}081}
\newcommand{\SimpleNotEither}{361}
\newcommand{\SimpleOverAlivePct}{503.2}
\newcommand{\SimpleOverDestivaPct}{52.8}
\newcommand{\SimpleOverAliveFactor}{6.0}
\newcommand{\SimpleOverDestivaFactor}{1.5}
\newcommand{\SimpleHardUniquePct}{38.4}
\newcommand{\SimpleAllUniquePct}{45.2}
\newcommand{\AliveTenMedianTime}{164.8}
\newcommand{\DestivaMedianTime}{2.1}
\newcommand{\SimpleHardMedianTime}{71.0}
\newcommand{\SimpleLoopMedianTime}{178.1}
\newcommand{\SharedAliveTen}{92}
\newcommand{\SharedDestiva}{532}
\newcommand{\RatioDestiva}{31.3}
\newcommand{\SpeedupAliveTen}{1.7}
\newcommand{\ProofsCutAndRewrite}{318}
\newcommand{\ProofsRewriteOnly}{722}
\newcommand{\ProofsCheckOnly}{19}
\newcommand{\ProofsStrengthened}{249}
\newcommand{\ProofsCut}{318}

\newcommand{\LoopsInduction}{99}
\newcommand{\LoopsPeeled}{19}
\newcommand{\LoopsSimpleProved}{116}
\newcommand{\LinuxInductionWithinMinutePct}{53.1}
\newcommand{\QemuInductionWithinMinutePct}{28.0}
\newcommand{\QemuLoopsManyProved}{9}
\newcommand{\QemuLoopsVectorProved}{17}

\newcommand{\ReplayAccepted}{1{,}061}
\newcommand{\ReplayProofsAccepted}{1{,}059}
\newcommand{\ReplayMedianTime}{2.3}
\newcommand{\ReplayNinetyTime}{10.1}
\newcommand{\ReplayMaxTime}{652.9}
\newcommand{\ReplayPercent}{3}
\newcommand{\ReplayMaxSearchTime}{160.5}
\newcommand{\TamperForgeries}{196}
\newcommand{\TamperRejected}{196}
\newcommand{\DestivaRefutedVerified}{15}

\newcommand{\LostCases}{140}
\newcommand{\LostOutOfTime}{100}
\newcommand{\LostOutOfSearch}{24}
\newcommand{\LostRefuted}{1}
\newcommand{\LostSupport}{15}
\newcommand{\LostSearched}{124}
\newcommand{\LostSearchedPct}{88.6}
\newcommand{\CauseA}{60}
\newcommand{\CauseB}{21}
\newcommand{\CauseC}{20}
\newcommand{\CauseD}{17}
\newcommand{\CauseE}{6}
\newcommand{\WholeVerified}{22}
\newcommand{\WholeChecked}{60}

\newcommand{\TimeRerunCases}{4{,}024}
\newcommand{\TimeRerunVerified}{161}
\newcommand{\TimeRerunWithinTen}{47}
\newcommand{\TimeRerunAfterTen}{114}
\newcommand{\MovesCases}{194}
\newcommand{\MovesFewest}{11}
\newcommand{\MovesMost}{13}
\newcommand{\CoresHalfVerified}{906}
\newcommand{\CoresTwoVerified}{1{,}173}

\newcommand{\AblationCases}{1{,}059}
\newcommand{\NoCutVerified}{781}
\newcommand{\NoRewriteVerified}{654}
\newcommand{\NoRewriteLoop}{6}
\newcommand{\NoRewriteHard}{648}
\newcommand{\AblationNeither}{218}
\newcommand{\AblationLoopNeither}{112}
\newcommand{\NoCutRatio}{0.4}
\newcommand{\NoRewriteRatio}{0.4}

\newcommand{\LinuxFunctions}{202{,}509}
\newcommand{\LinuxLoops}{16{,}903}
\newcommand{\LinuxAliveMedianTime}{0.2}
\newcommand{\LinuxAliveNinetyTime}{0.4}
\newcommand{\LinuxInScopeAcyclic}{60{,}630}
\newcommand{\LinuxInScope}{77{,}533}
\newcommand{\LinuxSimpleVerified}{3{,}138}
\newcommand{\LinuxSimpleLoopPct}{0.2}
\newcommand{\LinuxVerified}{57{,}485}
\newcommand{\LinuxVerifiedPct}{28.4}
\newcommand{\LinuxAliveSharePct}{94.5}
\newcommand{\LinuxSimpleSharePct}{5.5}
\newcommand{\LinuxInScopeVerifiedPct}{74.1}
\newcommand{\LinuxInScopeAcyclicVerifiedPct}{94.8}
\newcommand{\LinuxTotalHours}{1{,}235.3}
\newcommand{\LinuxElapsedHours}{19.3}
\newcommand{\LinuxTotalProofHours}{44.6}
\newcommand{\LinuxTotalProofHoursPct}{3.6}
\newcommand{\LinuxProofsWithinMinutePct}{90.2}
\newcommand{\LinuxMinuteTotalVerified}{57{,}178}
\newcommand{\LinuxMinuteVerifiedPct}{28.2}
\newcommand{\LinuxMinuteInScopeVerifiedPct}{73.7}
\newcommand{\LinuxMinuteTotalKeptPct}{99.5}
\newcommand{\LinuxMinuteTotalHours}{361.8}
\newcommand{\LinuxMinuteElapsedHours}{5.7}
\newcommand{\LinuxMinuteCostSavePct}{70.7}
\newcommand{\LinuxReplayMedianTime}{0.9}
\newcommand{\LinuxSubNet}{11{,}294}
\newcommand{\LinuxSubNetPct}{27.6}
\newcommand{\LinuxSubGpu}{9{,}184}
\newcommand{\LinuxSubGpuPct}{29.5}
\newcommand{\LinuxSubFs}{6{,}414}
\newcommand{\LinuxSubFsPct}{25.2}
\newcommand{\LinuxSubKernel}{5{,}931}
\newcommand{\LinuxSubKernelPct}{28.0}
\newcommand{\LinuxSubMm}{3{,}703}
\newcommand{\LinuxSubMmPct}{26.6}
\newcommand{\LinuxSubCrypto}{985}
\newcommand{\LinuxSubBestPct}{37.5}
\newcommand{\QemuFunctions}{86{,}905}
\newcommand{\QemuLoops}{11{,}184}
\newcommand{\QemuAliveMedianTime}{0.2}
\newcommand{\QemuAliveNinetyTime}{2.3}
\newcommand{\QemuInScopeAcyclic}{60{,}095}
\newcommand{\QemuInScope}{71{,}279}
\newcommand{\QemuSimpleVerified}{7{,}213}
\newcommand{\QemuSimpleLoopPct}{6.6}
\newcommand{\QemuVerified}{55{,}819}
\newcommand{\QemuVerifiedPct}{64.2}
\newcommand{\QemuAliveSharePct}{87.1}
\newcommand{\QemuSimpleSharePct}{12.9}
\newcommand{\QemuInScopeVerifiedPct}{78.3}
\newcommand{\QemuInScopeAcyclicVerifiedPct}{91.6}
\newcommand{\QemuTotalHours}{2{,}440.0}
\newcommand{\QemuElapsedHours}{38.1}
\newcommand{\QemuTotalProofHours}{213.6}
\newcommand{\QemuTotalProofHoursPct}{8.8}
\newcommand{\QemuProofsWithinMinutePct}{61.4}
\newcommand{\QemuMinuteTotalVerified}{53{,}037}
\newcommand{\QemuMinuteVerifiedPct}{61.0}
\newcommand{\QemuMinuteInScopeVerifiedPct}{74.4}
\newcommand{\QemuMinuteTotalKeptPct}{95.0}
\newcommand{\QemuMinuteTotalHours}{514.0}
\newcommand{\QemuMinuteElapsedHours}{8.0}
\newcommand{\QemuMinuteCostSavePct}{78.9}
\newcommand{\QemuReplayMedianTime}{2.4}
\newcommand{\QemuSubArm}{10{,}828}
\newcommand{\QemuSubArmPct}{73.4}
\newcommand{\QemuSubXeightysix}{2{,}442}
\newcommand{\QemuSubXeightysixPct}{60.7}
\newcommand{\QemuSubHwNet}{2{,}360}
\newcommand{\QemuSubHwNetPct}{72.1}
\newcommand{\QemuSubVirtio}{1{,}610}
\newcommand{\QemuSubVirtioPct}{70.0}
\newcommand{\QemuSubBlock}{1{,}661}
\newcommand{\QemuSubBlockPct}{52.6}
\newcommand{\QemuSubHwMisc}{2{,}025}
\newcommand{\QemuSubBestPct}{79.4}
\newcommand{\AppsReplayUnfinished}{12}

\newcommand{\QemuVecSeconds}{58.9}
\newcommand{\QemuVecInterposes}{4}
\newcommand{\QemuVecWindows}{19}
\newcommand{\QemuVecReplaySeconds}{9.6}
\newcommand{\QemuVecReplayQueries}{34}
\newcommand{\FiatSeconds}{460.8}
\newcommand{\FiatSourceSize}{180}
\newcommand{\FiatTargetSize}{69}
\newcommand{\FiatCuts}{8}
\newcommand{\FiatStrengthened}{6}
\newcommand{\FiatReplaySeconds}{19.8}
\newcommand{\FiatReplayQueries}{56}

\newcommand{\PbpVerified}{742}
\newcommand{\PbpPct}{24.4}
\newcommand{\SimpleOverPbpFactor}{1.3}
\newcommand{\PbpOnly}{121}
\newcommand{\RatioPbp}{37.2}
\newcommand{\PbpHours}{338.8}
\newcommand{\PbpSimpleHours}{337.0}
\newcommand{\PbpOnlyOutOfTime}{76}
\newcommand{\PbpOnlyOutOfSearch}{20}
\newcommand{\PbpOnlyOutOfSupport}{25}
\newcommand{\PbpOnlyLost}{50}

\setbool{ShowAppendix}{true}

\begin{document}

\date{}

\title{\Large \bf Interactive Translation Validation for Real-World Systems}

\author{
{\rm
Cong Li$^\dag$
\quad
Yunbo Ni$^\ddag$
\quad
Shaohua Li$^\ddag$
\quad
Zhendong Su$^\dag$}\\
$^\dag$ETH Zurich
\quad
$^\ddag$The Chinese University of Hong Kong
}

\maketitle

\begin{abstract}
Critical systems face a performance-trust dilemma:
aggressive optimizations like \lstcode{-O3} risk miscompilation bugs, while
verified compilers lag in performance.
Our long-term goal is \emph{verified \lstcode{-O3}} for all critical systems through translation validation (TV).
As a first step, we address a central challenge in state-of-the-art SMT-based TV: monolithic SMT solving does not scale in practice.
Our key contribution reformulates TV from one-shot SMT solving into \emph{checked proof search}.
We introduce \emph{interactive translation validation} (\itvframework), which reduces whole-function validation to small, SMT-tractable checks via verifiable rewriting and decomposition, including loop induction.
Built on \itvframework, our automated prover \alivepp verifies the intraprocedural middle-end optimizations of LLVM's \lstcode{-O3} using the pipeline's transformations and analyses as untrusted hints for backtracking search.
On \lstcode{-O3}-optimized loop-free functions across \nPrograms{} real-world C projects, \alivepp verifies \SimpleOverAlivePct\% more cases than \alive (\SpeedupAliveTen$\times$ faster on shared cases) and \SimpleOverDestivaPct\% more than \destiva, without trusting compiler analyses.
It also proves \SimpleLoopPct\% of loop-containing functions for arbitrary iteration counts, which neither baseline supports.
On Linux and QEMU, \alivepp validates \LinuxVerifiedPct\% (\LinuxInScopeVerifiedPct\% in scope) and \QemuVerifiedPct\% (\QemuInScopeVerifiedPct\% in scope) of \lstcode{-O3}-optimized functions are correct, respectively.
\alivepp also finds two bugs (where one fixed) in \alive due to incorrect memory modeling.
Together, these results show that \itvframework and \alivepp take a promising step toward verified \lstcode{-O3} and provide a practical foundation for it.
GitHub: \url{https://github.com/connglli/alive-next}.
\end{abstract}

\section{Introduction}
\label{sec:intro}

Critical systems such as OS kernels and hypervisors face a \emph{performance-trust dilemma}~\cite{li2023spoq,sewell2013seL4tv}:
developers test, analyze, and even verify source code, but deployed systems execute the compiler's optimized output.
Consequently, miscompilation bugs in aggressive pipelines (\eg, LLVM's \lstcode{-O3}) can silently invalidate established source-level guarantees~\cite{yang2011csmith,le2014emi,chopra2026reify}.
Although verified compilers like CompCert~\cite{leroy2009compcert} avoid this risk, they lag in performance and language support~\cite{kang2018crellvm}.
Real-world systems thus often use conservative GCC or LLVM optimizations,
leaving the compiler in their trusted base
unless protected by post-hoc validation~\cite{li2023spoq,sewell2013seL4tv}.
In fact, Linux and QEMU likewise default to \lstcode{-O2} to limit such risks~\cite{linusemailo2o3}.

Our long-term goal is \emph{enabling critical systems to achieve both performance and trust with verified \lstcode{-O3}}:
proving that aggressive compilation preserves behavior from C to machine code.
To our knowledge, no prior work has pursued this end-to-end goal.
As a first step toward this goal, in this paper, we tackle the core middle-end stage:
function-level \lstcode{-O3} optimizations,
and our target is LLVM.
In fact, translation validation (TV)~\cite{pnueli1998translation,necula2000translation} advances this goal without verifying the compiler.
For each function, TV checks \emph{refinement}, written $S \refby T$, ensuring every behavior of optimized target $T$ is allowed by source $S$.
However, validating a \lstcode{-O3}-optimized function, even without loops, is much harder than checking a local transformation at which state-of-the-art TV excels~\cite{lopes2015alive,lopes2021alive2,leroy2009compcert,dubey2026volta}.

\begin{figure}[t]
    \centering
    \renewcommand{\codefontsize}{\scriptsize}
    \begin{subfigure}[t]{0.525\linewidth}
\highlightmultilines{-8}
\begin{lstlisting}
define i32 @src(
  i32 noundef %x, %y, %z
) {
  %a = and i32 %x, 255
  %b = or i32 %a, 256
  %c = and i32 %z, 15
  %d = add i32 %b, %c
  %e = mul i32 %y, 8
  ; decompose: %a < %d
  %f = sub i32 %d, %a
  %g = icmp ult i32 %a, %d
  %h = select i1 %g, i32 %f, i32 0
  %i = mul i32 %h, %e
  ret i32 %i
}
\end{lstlisting}
    \end{subfigure}
    \hfill
    \begin{subfigure}[t]{0.455\linewidth}
\highlightmultilines{+8}
\begin{lstlisting}[numberstyle={\let\thelstnumber\empty}]
define i32 @tgt(
  i32 noundef %x, %y, %z
) {
  %a = and i32 %x, 255
  %b = or i32 %a, 256
  %c = and i32 %z, 15
  %d = add i32 %b, %c
  %e = shl i32 %y, 3
  ; decompose: %a < %d
  %h = sub nuw i32 %d, %a


  %i = mul i32 %h, %e
  ret i32 %i
}
\end{lstlisting}
    \end{subfigure}
    \caption{
        A source and its correctly optimized target in LLVM IR.
        \alive times out after 10\,min when verifying this small case.
        Comments mark the decomposition and assertion used to verify the suffixes after the highlighted rewrite in the prefix.
    }
    \label{fig:acyclic-example}
\end{figure}

The primary challenge is that state-of-the-art TV relies on SMT (satisfiability modulo theories), yet \emph{monolithic SMT solving does not scale in practice}.
For LLVM, its de facto translation validator \alive~\cite{lopes2021alive2} encodes function behaviors and refinement in SMT queries that can be expensive to solve.
On LLVM's \lstcode{-O3} output of \nTotal{} functions from \nPrograms{} real-world C projects, a 1\,min timeout verifies only small loop-free functions, leaving over \AliveMinUnverifiedPct\% of larger or looping functions unverified.
Extending the timeout to 10\,min proves only \AliveTenPct\% of loop-free cases.
\Cref{fig:acyclic-example} shows one such example.
To reduce timeouts, \destiva~\cite{mikek2026destiva} removes unchanged code from the SMT encoding and replaces it with trusted facts from LLVM analyses.
Yet hard reasoning often remains in the untrimmed code, and bugs in LLVM analyses can make its validation unsound~\cite{jubi2020testing}.
Also, SMT-based TV cannot verify loops:
its bounded unrolling can expose counterexamples but cannot prove refinement for arbitrary iteration counts.

\smalltitle{From SMT solving to proof search}
Our key contribution is a \emph{problem reformulation}:
we turn TV from one-shot SMT solving into checked proof search to handle optimizations as aggressive as \lstcode{-O3}.
Verification has a classic answer to a claim too hard to prove directly: break it into tractable steps.
We bring this principle to TV.
Our observation is that the source and target often compute the same intermediate values, even though they use different instructions.

The idea is to decompose source and target functions into smaller pieces tractable to one-shot SMT solving, connected by \emph{verifiable} pre- and post-conditions.
When SMT cannot validate a piece, we transform the source toward the target with \emph{verifiable} rewrites, exposing matches for further decomposition.
An \emph{untrusted prover} can then leverage LLVM's \lstcode{-O3} pipeline to search for decompositions and rewrites validated by \emph{trusted checkers}, and produce a \emph{certificate} that a small \emph{trusted kernel} replays without repeating the proof search.
We call it \emph{interactive translation validation} (\itvframework, \Cref{sec:itv}).

\smalltitle{Interactive translation validation}
\itvframework separates untrusted proof search from trusted checking, much like interactive theorem provers (ITPs)~\cite{gordon1979edinburgh,moura2021lean4}, where goals are rewritten and split through exposed tactics, while a small kernel checks each step.
\itvframework's nine \emph{tactics} rest on two complementary mechanisms: \emph{rewriting} and \emph{decomposition}.
In either case, \itvframework verifies, rather than trusts, every proposed correspondence.

\smallsmalltitle{Rewriting to bring programs closer}
Rewriting tactics (\Cref{ssec:tactics-rewrite}) such as \itvtactic{rewrite} rewrite the source, target, or both, checking each step locally for refinement.
In \Cref{fig:acyclic-example}, applying
\lstcode{u * 8 => u << 3}
transforms Line~8 of \lstcode{@src} into \lstcode{shl i32 \%y, 3}, identical to Line~8 of \lstcode{@tgt}.
Rather than trusting the rewrite, \itvframework verifies it with \alive in $\sim$230\,ms.

\smallsmalltitle{Decomposition to make checks smaller}
Decomposition tactics (\Cref{ssec:tactics-decomp}) such as \itvtactic{cut} split the source and target into prefixes and suffixes connected by intermediate assertions that \itvframework verifies.
The assertions serve as both prefix postconditions and suffix preconditions.
In \Cref{fig:acyclic-example}, cutting at Line~9 yields identical prefixes (Lines~4--8) after the preceding rewrite.
Assuming \lstcode{\%a < \%d}, \alive then verifies the suffixes (Lines~10--14) in 60\,ms, whereas validating the whole pair times out after 10 minutes.
The assertion is essential:
without it, inputs like \lstcode{\%a = 8} and \lstcode{\%d = 0} cause unsigned underflow in \lstcode{@tgt}'s \lstcode{sub nuw} (Line~10), violating its \lstcode{nuw} constraint.
Rather than trusting the assertion, \itvframework checks it with \alive:
it indeed holds at Line~9 because \lstcode{\%a <= 255} and \lstcode{\%d >= 256}.

\smallsmalltitle{Induction to validate loop refinement}
Rewriting and decomposition also reduce loop validation to per-iteration checks,
which can be proved recursively in \itvframework.
Loops are decomposed at the loop header using a loop invariant as the assertion.
\itvframework checks that the invariant holds initially, is preserved by each iteration, and ensures per-iteration source-target refinement.
By induction, refinement holds for any finite iteration count, while one-to-one iteration correspondence ensures that the target can diverge only if the source can.
When loops do not correspond one-to-one, they are rewritten on either side and \itvframework verifies the rewrite's correctness structurally.

\smalltitle{\alivepp: \lstcode{-O3}-guided proof search}
Built on \itvframework, our automated prover \alivepp (\Cref{sec:alivepp})
accepts a source and a target, and
produces a certificate that the \itvframework kernel can replay.
Because consecutive intermediate programs in LLVM's \lstcode{-O3} pipeline differ only slightly, they expose local matches for rewriting and decomposition.
\alivepp therefore rewrites the source along \lstcode{-O3} first,
then uses depth-first search to decompose the remaining at SMT bottlenecks and loop headers,
drawing assertions from LLVM's analyses at each decomposition point.
\alivepp is untrusted:
\itvframework's trusted checkers validate every proposed rewrite and decomposition, and \alivepp{} searches for alternatives or backtracks when validation fails.

\smalltitle{Verifying \lstcode{-O3}-optimized systems}
Across \nCases{} functions from \nPrograms{} real-world C projects, including SQLite and QuickJS, optimized in isolation using LLVM’s \lstcode{-O3}, \alivepp verifies functions that existing tools cannot handle (\Cref{sec:benchmark}).
Within one minute, it verifies 14.4\% of the \nHard{} loop-free functions on which \alive times out.
With ten minutes, this coverage rises to \SimpleHardPct\%, outperforming \alive by \SimpleOverAlivePct\% and \destiva by \SimpleOverDestivaPct\%.
\alivepp is \SpeedupAliveTen$\times$ faster than \alive on shared cases, while providing trust guarantees absent from \destiva.
Beyond loop-free code, \alivepp verifies \SimpleLoopPct\% of \nLoops{} functions containing loops, a capability supported by neither \alive nor \destiva.

When applied to verify \lstcode{-O3}-optimized Linux and QEMU (\Cref{sec:rq5}),
\alivepp successfully establishes intraprocedure-level \lstcode{-O3} refinement for about \LinuxVerifiedPct\% of Linux's and \QemuVerifiedPct\% of QEMU's functions;
excluding functions with \itvframework-unsupported features (\eg, inline assembly),
coverage reaches \LinuxInScopeVerifiedPct\% and \QemuInScopeVerifiedPct\%, respectively.
While \itvframework's trusted checkers handle most small cases directly, \alivepp addresses the hardest remaining cases involving large functions.
To our knowledge, this is the first application of TV to systems of Linux's or QEMU's scale to date.

\smalltitle{Contributions}
These results establish \itvframework as a promising foundation for verifying the remaining functions and optimizations toward our long-term goal: \emph{verified \lstcode{-O3}}.
\begin{itemize}
    \item We reformulate translation validation as checked proof search and build \emph{interactive translation validation} to support untrusted proof search with trusted checking.
    \item We develop \alivepp{}, an automated prover for LLVM's \lstcode{-O3} optimizations, guided by the \lstcode{-O3} optimization pipeline.
    \item We evaluate \alivepp{} on real-world systems, verifying function-level \lstcode{-O3} optimizations for \LinuxVerifiedPct\% of Linux functions and \QemuVerifiedPct\% of QEMU functions for the first time.
\end{itemize}

\section{Overview and Illustrative Examples}
\label{sec:overview-examples}

\subsection{Background and Notation}
\label{ssec:background}

\smalltitle{LLVM IR}
LLVM IR is a typed, low-level language in static single assignment (SSA) form:
each SSA value is defined once, with \lstcode{phi} instructions selecting values from incoming control-flow edges.
Integer types such as \lstcode{i32} represent fixed-width bit vectors;
signedness is determined by operations rather than types.
For example, \lstcode{icmp ult i32} and \lstcode{icmp slt i32} perform unsigned and signed less-than comparisons, respectively.
By default, integer addition (\lstcode{add iN}), subtraction (\lstcode{sub iN}), and multiplication (\lstcode{mul iN}) wrap modulo $2^N$.

Flags such as \lstcode{nsw} (no signed wrap) and \lstcode{nuw} (no unsigned wrap) impose additional constraints.
For example, \lstcode{add i8 1, 127} wraps to \lstcode{-128} (\lstcode{0x80}),
whereas \lstcode{add nsw i8 1, 127} produces \lstcode{poison} because the result is not representable as a signed 8-bit integer.
This special value denotes an invalid computation but does not immediately trigger undefined behavior (UB).
Instead, it propagates through most consuming operations:
\lstcode{add i8 \%a, \%b}, for example, produces \lstcode{poison} if either operand is \lstcode{poison}.
Certain uses, such as branching (\lstcode{br i1}) on a \lstcode{poison} condition, trigger UB.
The intrinsic \lstcode{@llvm.assume} likewise triggers UB on a \lstcode{false} or \lstcode{poison} condition, allowing us to encode preconditions and loop invariants.

\smalltitle{Refinement}
A target program $T$ refines a source program $S$, written $S \refby T$, if, for every input, every behavior of $T$ is allowed by $S$.
$S \refbyp{\psi} T$ establishes the refinement for inputs satisfying the precondition $\psi$.
A program run can exhibit one of three behaviors: return a value together with a final memory state, either of which may contain \lstcode{poison}; have UB; or diverge (\ie, run forever).
Under LLVM IR semantics:
(1) if $S$ has UB on an input, $T$ may exhibit any behavior on that input;
(2) if $S$ returns \lstcode{poison}, $T$ may return either \lstcode{poison} or any non-poison value, provided that the final memory states also satisfy refinement;
(3) in the absence of UB and \lstcode{poison}, refinement reduces to equivalence.
Refinement is transitive:
if $S \refby U$ and $U \refby T$,
then $S \refby T$.
This property supports our rewrites, allowing us to establish a refinement through a sequence of intermediate programs.
Refinement is compositional:
if $S = S_1;S_2$ and $T = T_1;T_2$, and $S_1 \refby T_1$ and $S_2 \refby T_2$, then $S \refby T$.

\smalltitle{Hoare logic}
A Hoare triple $\{P\}\,C\,\{Q\}$ describes program properties:
every normally terminating, defined execution of a program fragment $C$ starting in a state satisfying the precondition $P$ ends in a state satisfying the postcondition $Q$.
Hoare logic is compositional:
if $\{P\}\,C_1\,\{\psi\}$ and $\{\psi\}\,C_2\,\{Q\}$ hold,
then $\{P\}\,C_1;C_2\,\{Q\}$ holds.
This principle underlies our decomposition of $S$, written $S = S_p \{\psi\} S_q$, where an intermediate assertion $\psi$ serves as both the postcondition of the prefix $S_p$ and the precondition of the suffix $S_q$.
Together with the compositionality of refinement, this lets us split programs at an assertion and check refinement of each part separately.

\begin{figure}[tb]
    \centering
    \includegraphics[width=\linewidth]{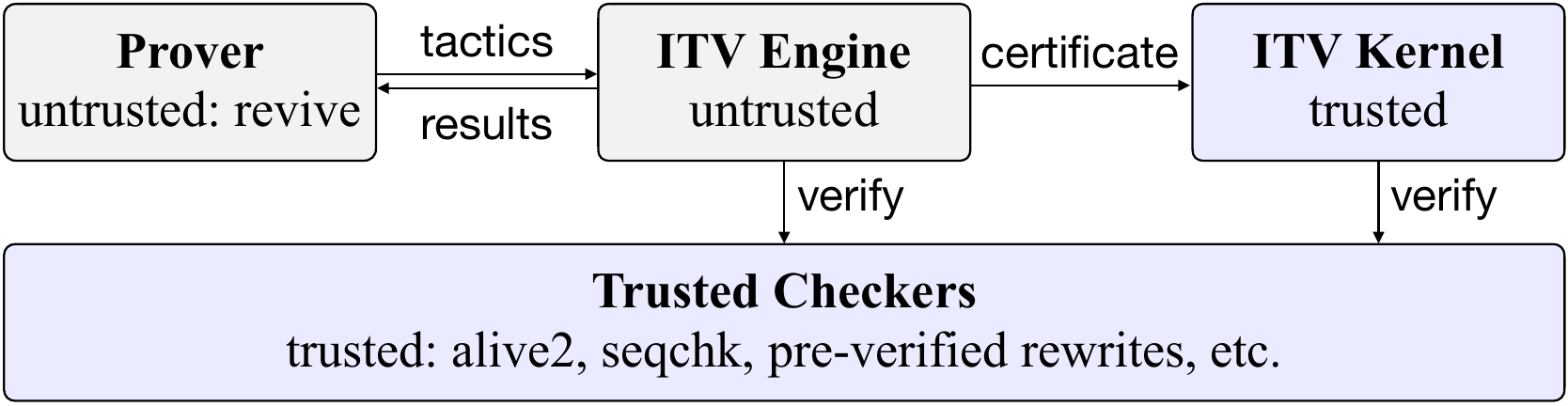}
    \caption{
        \itvframework overview:
        An untrusted prover (\eg, \alivepp) submits tactics to the untrusted engine, which checks each tactic using trusted checkers.
        Once a proof is found, the engine emits a certificate that the standalone kernel replays.
    }
    \label{fig:overview}
\end{figure}

\begin{figure}[tb]
    \centering
    \hspace*{\fill}%
    \begin{minipage}[c]{0.36\linewidth}
        \begin{subfigure}{\linewidth}
            \centering
            \includegraphics[width=\linewidth]{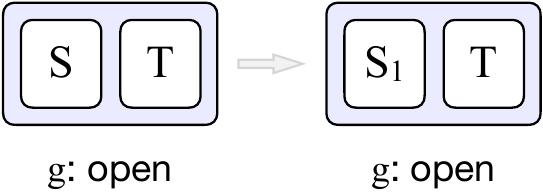}
            \caption{Rewrite}
            \label{fig:goal-rewrite}
        \end{subfigure}
        \par\medskip
        \begin{subfigure}{\linewidth}
            \centering
            \includegraphics[width=\linewidth]{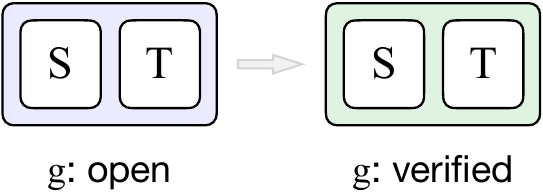}
            \caption{Check}
            \label{fig:goal-check}
        \end{subfigure}
    \end{minipage}
    \hfill
    \begin{minipage}[c]{0.495\linewidth}
        \begin{subfigure}{\linewidth}
            \centering
            \includegraphics[width=\linewidth]{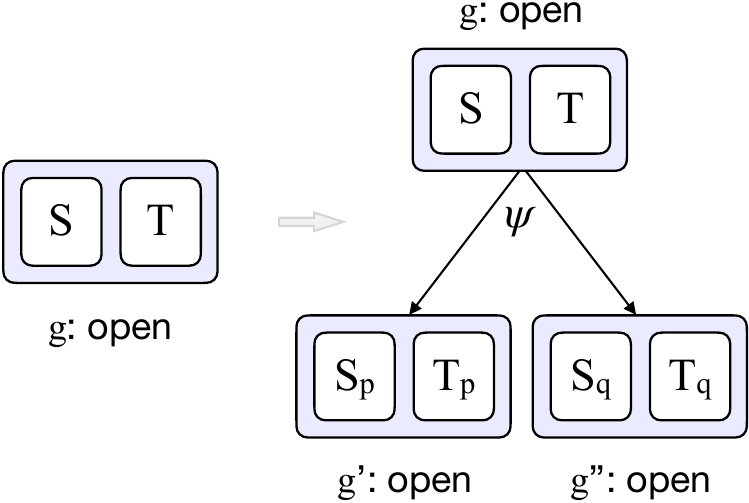}
            \caption{Decompose}
            \label{fig:goal-decompose}
        \end{subfigure}
    \end{minipage}
    \hspace*{\fill}
    \caption{
        Goal-state changes from successful tactic applications.
        Each goal is a node in the ITV engine's goal tree.
        (a) A rewriting tactic transforms one side into a refined form.
        (b) A checking tactic closes the goal, marking it \lstcode{verified}.
        (c) A decomposition tactic splits the goal into two subgoals.
    }
    \label{fig:goals}
\end{figure}

\subsection{\itvframework Overview}
\label{ssec:overview}

\Cref{fig:overview} shows the three roles in \itvframework.
A prover such as \alivepp proposes tactics to the engine, which accepts them only after validation by \itvframework-trusted checkers such as \alive.
The engine maintains the proof state as a \emph{goal tree}:
each goal asserts a target-to-source refinement, with the root representing the original one.
A successful tactic application
rewrites one side of a goal (\Cref{fig:goal-rewrite}),
decomposes a goal into subgoals (\Cref{fig:goal-decompose}), or
closes a goal after a successful trusted check (\Cref{fig:goal-check}).
On failure, the prover must search for alternative tactics.
Once all leaf goals are verified, the engine emits a certificate containing the final verified goal tree.
The engine also terminates if the prover supplies a counterexample refuting the original refinement.
The kernel replays the certificate following the tree to verify every rewrite, decomposition, and check independently.
It shares no dependencies with the engine and the prover, so neither is trusted.

\begin{figure}[tb]
    \centering
    \includegraphics[width=.95\linewidth]{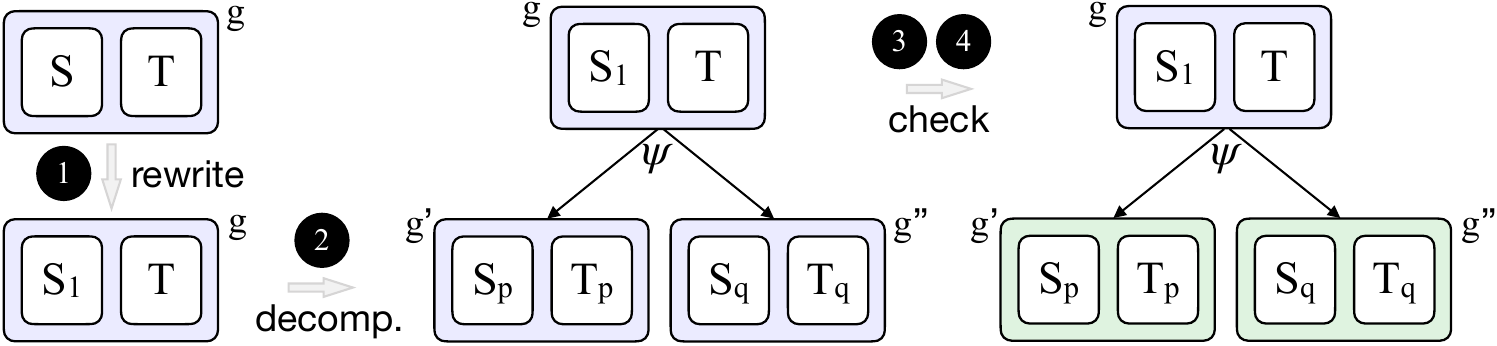}
    \caption{
        Proof process for \Cref{fig:acyclic-example}.
        \blackcircled{1}: Rewrite $S$ (\lstcode{@src}) at Line~8 using \lstcode{u * 8 => u << 3}.
        \blackcircled{2}: Decompose $S_1$ and $T$ at Line~9 with the assertion \lstcode{\%a < \%d}.
        \blackcircled{3}: Check $S_p$ and $T_p$ syntactically.
        \blackcircled{4}: Check $S_q$ and $T_q$ with \alive.
        All leaf goals are then verified: refinement is proved.
    }
    \label{fig:acyclic-example-goal-tree}
\end{figure}

\subsection{Verifying a Loop-Free Example}
\label{ssec:loop-free-example}

The example in \Cref{fig:acyclic-example}, on which \alive times out after 10 minutes, can be proved in four steps with \itvframework.
The root goal $g$ is the original claim $S \refby T$, where $S$ is \lstcode{@src} and $T$ is \lstcode{@tgt}.

\noindent
\blackcircled{1}: \emph{Rewrite the source}.
The first tactic replaces the multiplication at Line~8 of $S$ with a shift.
The ITV engine extracts the changed lines from $S$ and $S_1$ and checks the \emph{local} refinement:
\lstcode{mul i32 \%y, 8} $\refby$ \lstcode{shl i32 \%y, 3}.
Because the surrounding code is unchanged, this local check suffices to validate the rewrite.
\alive succeeds in 230\,ms, so the engine accepts the tactic and changes the goal from $g: S \refby T$ to $g: S_1 \refby T$, where $S_1$ replaces Line~8 with \lstcode{\%e = shl i32 \%y, 3}.
A source rewrite thus moves forward toward the target;
a target rewrite would move backward, replacing $T$ with $T_1$ such that $T_1 \refby T$.

\begin{figure}[tb]
\renewcommand{\codefontsize}{\scriptsize}
\begin{subfigure}[t]{.495\linewidth}
\begin{lstlisting}
define i32 @Sp(
  i32 noundef %x, %y, %z
){
  ; ... (the top of S1:
  ; ...  @src's lines 1-7)
  %e = shl i32 %y, 3
  ret i32 call @h(%a, %d, %e)
}
declare i32 @h(i32,i32,i32)
\end{lstlisting}
\end{subfigure}
\hfill
\begin{subfigure}[t]{.495\linewidth}
\begin{lstlisting}[numbers=none]
define i32 @Tp(
  i32 noundef %x, %y, %z
){
  ; ... (the top of T:
  ; ...  @tgt's lines 1-7)
  %e = shl i32 %y, 3
  ret i32 call @h(%a, %d, %e)
}
declare i32 @h(i32,i32,i32)
\end{lstlisting}
\end{subfigure}%
\vspace{-1.1em}
\\
\begin{subfigure}[t]{.495\linewidth}
\highlightmultilines{2,3}
\begin{lstlisting}
define i32 @Sq(i32 %a,%d,%e){
  %p = icmp ult i32 %a, %d
  call @llvm.assume(i1 %p)
  ; ... (the bottom of S1:
  ; ...  @src's lines 10-14)
}
\end{lstlisting}
\end{subfigure}
\hfill
\begin{subfigure}[t]{.495\linewidth}
\highlightmultilines{2,3}
\begin{lstlisting}[numberstyle={\let\thelstnumber\empty}]
define i32 @Tq(i32 %a,%d,%e){
  %p = icmp ult i32 %a, %d
  call @llvm.assume(i1 %p)
  ; ... (the bottom of T:
  ; ...  @tgt's lines 10-14)
}
\end{lstlisting}
\end{subfigure}
\caption{
    Prefix and suffix functions obtained by decomposing both programs of \Cref{fig:acyclic-example} at Line~9.
    Highlighted lines encode the preconditions used to verify suffix refinement.
}
\label{fig:acyclic-example-decompose}
\end{figure}

\noindent
\blackcircled{2}: \emph{Decompose both programs}.
The second tactic splits both sides of $g$ at Line~9 using the assertion $\psi$: \lstcode{\%a < \%d}.
As shown in \Cref{fig:acyclic-example-decompose}, \itvframework outlines Lines~10--14 of $S_1$ and $T$, replacing each region with a call to \lstcode{@h} to obtain $S_p$ and $T_p$.
\itvframework asks the prover to supply arguments for both calls.
$S_q$ and $T_q$, each incorporating the highlighted assertion, are distinct instantiations of \lstcode{@h}.
\itvframework accepts the tactic only if the decomposition is valid.
To validate $\psi$, it appends the assertion as a postcondition of $S_p$, as shown below, and checks whether the resulting program refines $S_p$ (\lstcode{@Sp} in \Cref{fig:acyclic-example-decompose}):
{
\renewcommand{\codefontsize}{\scriptsize}
\highlightmultilines{4,5}
\begin{lstlisting}
define i32 @Sp.assume(i32 noundef %x, i32 %y, i32 %z) {
  ; ... (the top of S1: lines 1-7 of @src)
  %e = shl i32 %y, 3
  %p = icmp ult i32 %a, %d
  call void @llvm.assume(i1 %p)
  ret call @h(%a, %d, %e)
}
declare i32 @h(i32, i32, i32)
\end{lstlisting}
}
This check relies on the fact that a false assumption in LLVM induces UB:
it succeeds only if every run of $S_p$ that reaches the call (Line~6) satisfies $\psi$, wherever $S_p$ is defined.

In this case, the decomposition splits $g: S_1 \refby T$ into $g': S_p \refby T_p$ and $g'': S_q \refbyp{\psi} T_q$.
The assertion $\psi$ is necessary for $g''$:
without it, inputs such as \lstcode{\%a = 8} and \lstcode{\%d = 0} make the \lstcode{sub nuw} instruction in \lstcode{@tgt} (Line~10) produce \lstcode{poison}.

\noindent
\blackcircled{3}: \emph{Check $g'$ syntactically}.
After Step~1, $S_p$ and $T_p$ are syntactically identical, so the check tactic succeeds immediately without invoking \alive, which closes $g': S_p \refby T_p$.

\noindent
\blackcircled{4}: \emph{Check $g''$ with \alive}.
The final tactic checks $g'': S_q \refbyp{\psi} T_q$ with \alive, which succeeds in $\sim$60\,ms.
Since all tactic applications and leaf goals are verified, $S \refby T$ is proved.

\subsection{Verifying an Example with Loops}
\label{ssec:loop-example}

Consider a loop computing $s = \sum_{i=0}^{n-1} i$.
It increments \lstcode{\%i} from zero until \lstcode{\%i} is no longer less than \lstcode{\%n}, using a signed comparison.
The source $S$ increments \lstcode{\%i} with \lstcode{add nsw i32 \%i, 1}, while the target $T$ uses \lstcode{add nuw nsw i32 \%i, 1}.
This refinement is valid because \lstcode{\%i} remains non-negative throughout the loop.
However, \alive and \destiva{} can check the pair only for a bounded number of iterations.

\emph{The key is to express the loop recursively so that every subgoal to be checked is loop-free}.
\itvframework represents one loop iteration as \lstcode{@h}, with distinct source- and target-side instantiations, like \lstcode{@h} in \Cref{fig:acyclic-example-decompose}.
Within the instantiation function body, the back edge to the loop header is replaced by a call to \lstcode{@h} (highlighted green below) and the associated \lstcode{phi} values become arguments to \lstcode{@h}, representing running the next iteration \emph{recursively}.
\itvframework then decomposes $S$ and $T$ at the loop header, replacing each loop with a call to \lstcode{@h} for its first iteration.
The resulting prefixes are $S_p$ and $T_p$, respectively, while $S_q$ and $T_q$ are the corresponding instantiations of \lstcode{@h}.
The loop invariant $\varphi$: $\code{\%i}~\code{>=}_s~\code{0}$ serves as the assertion for this decomposition, and is added as a precondition before these calls and at the entry to both $S_q$ and $T_q$ (highlighted blue below):
\vspace{-1.5em}
\begin{figure}[H]
    \centering
    \renewcommand{\codefontsize}{\scriptsize}
    \begin{minipage}[t]{.495\linewidth}
\highlightmultilines{3,4,+5,8,9,15,16,+17}
\begin{lstlisting}
define i32 @Sp(i32 %i) {
  ; ... init %i = 0, %s = 0
  %q = icmp sge i32 %i, 0
  call void @llvm.assume(i1 %q)
  ret call @h(i32 %i, %s, %n)
}
define i32 @Sq(i32 %i, %s, %n) {
  %p = icmp sge i32 %i, 0
  call void @llvm.assume(i1 %p)
  %c = icmp slt i32 %i, %n
  br i1 %c, label %b, label %e
b:
  %sn = add nsw i32 %s, %i
  %in = add nsw i32 %i, 1
  %q = icmp sge i32 %in, 0
  call void @llvm.assume(i1 %q)
  ret call @h(i32 %in, %sn, %n)
e:
  ret i32 %s
}
declare i32 @h(i32, i32, i32)
\end{lstlisting}
    \end{minipage}\hfill
    \begin{minipage}[t]{.495\linewidth}
\highlightmultilines{3,4,+5,8,9,15,16,+17}
\begin{lstlisting}[numberstyle={\let\thelstnumber\empty}]
define i32 @Tp(i32 %i) {
  ; ... init %i = 0, %s = 0
  %q = icmp sge i32 %i, 0
  call void @llvm.assume(i1 %q)
  ret call @h(i32 %i, %s, %n)
}
define i32 @Tq(i32 %i, %s, %n) {
  %p = icmp sge i32 %i, 0
  call void @llvm.assume(i1 %p)
  %c = icmp slt i32 %i, %n
  br i1 %c, label %b, label %e
b:
  %sn = add nsw i32 %s, %i
  %in = add nsw nuw i32 %i, 1
  %q = icmp sge i32 %in, 0
  call void @llvm.assume(i1 %q)
  ret call @h(i32 %in, %sn, %n)
e:
  ret i32 %s
}
declare i32 @h(i32, i32, i32)
\end{lstlisting}
    \end{minipage}
\end{figure}
\vspace{-1.5em}
\noindent
This decomposition check and all remaining goals are loop-free, so they reuse the rewriting, decomposition, and checking mechanisms above.
For example, \alive directly checks $S_q \refbyp{\varphi} T_q$.
The invariant $\varphi$ is essential: without it, the check admits the unreachable state \lstcode{\%i == -1, \%n == 0}, where the target's increment causes unsigned overflow.
Thus, $T_q$ passes \lstcode{poison} to \lstcode{@h}, while $S_q$ passes 0.
By induction, the target loop refines the source loop for any finite iteration count.

Not all loop pairs match iterations one-to-one.
\itvframework provides rewriting tactics to \emph{unfold} loops by peeling iterations or unrolling the body on either side.
Because unfolding preserves behavior, \itvframework verifies it structurally.
\itvframework asks the prover to search for unfoldings that bring loops into lockstep.

\subsection{Proof Search and Replay}
\label{ssec:example-search-replay}

\smalltitle{Search}
\alivepp{} finds the proof in \Cref{fig:acyclic-example-goal-tree} for \Cref{fig:acyclic-example} using an InstCombine rewrite rule and a decomposition assertion synthesized from ValueTracking's range information.
During the process, \alivepp interacts with the engine to manipulate the goal tree, backtracking when needed.
Multiple proofs for the same source-target pair may also exist: applying tactics in the order \blackcircled{2}$\to$\blackcircled{1}$\to$\blackcircled{3}$\to$\blackcircled{4} also works, as does reaching the target through nine small rewrites.

\smalltitle{Replay}
The kernel replays \blackcircled{1}$\to$\blackcircled{2}$\to$\blackcircled{3}$\to$\blackcircled{4} without proof search, validating each tactic and intermediate check to establish that the target refines the source.
Analogous to proof-carrying code~\cite{necula1997pcc,necula1996safe}, the optimized code and certificate enable \emph{proof-carrying compilation};
or, within this work's scope, \emph{proof-carrying optimization}:
a third party can validate compilation by replaying the certificate with the kernel.

\section{Interactive Translation Validation}
\label{sec:itv}

\subsection{Assumptions}
\label{ssec:assumptions}

\smalltitle{No-\code{undef} model}
LLVM also includes \lstcode{undef}, a special value similar to \lstcode{poison}.
However, it is a legacy placeholder value that is being retired~\cite{lee2017taming,lobo2026towardsremoving}.
\itvframework therefore adopts a no-\lstcode{undef} model:
every scalar value is either concrete or \lstcode{poison}, and vectors and aggregates may contain \lstcode{poison} elements;
inputs are never \lstcode{undef};
and uninitialized memory contains \lstcode{poison}, as in \alive's memory model~\cite{lee2021memory}.
\itvframework rejects programs containing \lstcode{undef} constants.
Under this model, the \lstcode{noundef} attribute requires that a parameter contain no \lstcode{poison}.

\smalltitle{Semantics and support}
\itvframework inherits \alive's model of LLVM IR semantics and its coverage of LLVM IR features.
Consequently, unsupported features, such as inline assembly and atomic or volatile accesses, are outside the scope of \itvframework.
The model also provides no forward-progress guarantees:
it ignores LLVM's \lstcode{mustprogress} attribute and loop metadata,
which require loops to terminate or make observable progress.

\begin{table*}[tb]
    \centering
    \footnotesize
    \setlength{\tabcolsep}{.45em}
    \renewcommand{\lstcode}[1]{\lstinline[basicstyle=\ttfamily\footnotesize]|#1|}
    \caption{
        \itvframework's tactics, rules, and effects on the goal tree.
        Claims marked $\myvdash$ are derived through these rules; those marked $\mymodels$ are validated directly by a trusted checker.
        Each tactic has a 10\,s validation limit, except \itvtactic{check}.
    }
    \label{tab:tactics-and-rules}
    \begin{tabular}{llll}
    \toprule
    \textbf{Category} & \textbf{Tactic}
        & \textbf{Applied Rules} & \textbf{Effect on the Goal Tree} \\
    \midrule
    \textit{Check}
        & \itvtactic{check(goal,timeout)}
        & \itvtacticrule{Check}
        & Close a goal by trusted checkers within the specified timeout \\
    \midrule
    \multirow{4}{*}{\textit{Rewriting}}
        & \itvtactic{rewrite(goal,side,rule)}
        & \itvtacticrule{RwS},\itvtacticrule{RwT}
        & Rewrite one side of a goal by applying a pre-verified rewrite \\
    & \itvtactic{transact(goal,side,edits)}
        & \itvtacticrule{RwS},\itvtacticrule{RwT}
        & Rewrite one side of a goal by applying an arbitrary edit \\
    & \itvtactic{interpose(goal,program)}
        & \itvtacticrule{Intp}
        & Split a goal by placing an intermediate program between the two sides \\
    & \itvtactic{unfold(goal,side,how,header)}
        & \itvtacticrule{RwS},\itvtacticrule{RwT}
        & Peel or unroll a loop at its header \\
    \midrule
    \multirow{3}{*}{\textit{Decomposition}}
        & \itvtactic{cut(goal,cutpts,asserts,valmap)}
        & \itvtacticrule{Cut}
        & Split a goal by cutting both sides at a cut point in straight-line code \\
    & \itvtactic{induct(goal,headers,invariants)}
        & \itvtacticrule{Induct}
        & Split a goal by cutting both sides at a loop header \\
    & \itvtactic{case(goal,predicate)}
        & \itvtacticrule{Case}
        & Split a goal by classifying its inputs into cases based on the predicate \\
    \midrule
    \textit{Auxiliary}
        & \itvtactic{revert(goal,n)}
        & ---
        & Undo the specified number of most recent tactic applications to the goal \\
    \bottomrule
    \end{tabular}
    \par
    \begin{minipage}{\dimexpr\linewidth-2\fboxsep-2\fboxrule\relax}
    \[\begin{gathered}
        \inferrule*[right=Check]
          {\mymodels S \refbyp{\psi} T}
          {\myvdash S \refbyp{\psi} T}
        \hspace{0.6em}
        \inferrule*[right=RwS]
          {\mymodels S \refbyp{\psi} S'
           \quad \myvdash S' \refbyp{\psi} T}
          {\myvdash S \refbyp{\psi} T}
        \hspace{0.6em}
        \inferrule*[right=RwT]
          {\myvdash S \refbyp{\psi} T'
           \quad \mymodels T' \refbyp{\psi} T}
          {\myvdash S \refbyp{\psi} T}
        \hspace{0.6em}
        \inferrule*[right=Intp]
          {\myvdash S \refbyp{\psi} U
           \quad \myvdash U \refbyp{\psi} T}
          {\myvdash S \refbyp{\psi} T}
        \hspace{0.6em}
        \inferrule*[right=Case]
          {\myvdash S \refbyp{\psi \land c} T
           \quad \myvdash S \refbyp{\psi \land \neg c} T}
          {\myvdash S \refbyp{\psi} T}
        \\[.1em]
        \inferrule*[right=Cut]
          {S = S_p \{\psi_2\} S_q
           \quad T = T_p \{\psi_2\} T_q
           \\\\
           \mymodels S_p \refbyp{\psi_1} \{S_p; \psi_2\}
           \quad \myvdash S_p \refbyp{\psi_1} T_p
           \quad \myvdash S_q \refbyp{\psi_2} T_q}
          {\myvdash S \refbyp{\psi_1} T}
        \hspace{0.6em}
        \inferrule*[right=Induct]
          {S = S_p \{\varphi\} S_q
           \quad T = T_p \{\varphi\} T_q
           \\\\
           \mymodels S_p \refbyp{\psi} \{S_p; \varphi\}
           \quad \myvdash S_p \refbyp{\psi} T_p
           \quad \myvdash S_q \refbyp{\varphi} \{S_q; \varphi\}
           \quad \myvdash S_q \refbyp{\varphi} T_q}
          {\myvdash S \refbyp{\psi} T}
    \end{gathered}\]
    \end{minipage}
\end{table*}

\subsection{Engine, Tactics, and Trusted Checkers}
\label{ssec:tactics}

Under these assumptions, a \emph{goal} $g: S \refbyp{\psi} T$ asserts that $T$ refines $S$ on all inputs satisfying $\psi$.
The root goal has the precondition $\psi = \mathit{true}$;
starting from it, a prover searches for a proof by applying engine-provided \emph{tactics} to the \emph{goal tree}, rewriting, decomposing, or checking goals (\Cref{fig:goals}).
Any tactic application other than a checking tactic is rejected if validation does not succeed within 10\,s.
The root is verified once all leaves are verified, or refuted when \alive confirms a counterexample to the root.
\Cref{tab:tactics-and-rules} summarizes \itvframework's tactics and their rules.
Claims marked $\mymodels$ are validated by trusted checkers (\Cref{ssec:checkers}); those marked $\myvdash$ are derived by ITV using these rules.
The nine tactics fall into four categories: checking (\Cref{ssec:tactics-check}), rewriting (\Cref{ssec:tactics-rewrite}), decomposition (\Cref{ssec:tactics-decomp}), and others (\Cref{ssec:tactics-others}).

\subsubsection{Trusted Checkers}
\label{ssec:checkers}

The \itvframework engine accepts a tactic application once its validated local conditions hold, checked axiomatically or by \seqcheck or \alive.
It records any remaining proof obligations as open subgoals until proved.

\seqcheck allows only \emph{structural changes}, such as
renaming, block merging, constant-branch folding, and loop rotation or peeling.
It traverses the two control-flow graphs in parallel from their entries and
compares instructions one by one, by treating them as uninterpreted operations until all jointly reachable block pairs have been examined.
The inputs to each instruction pair under comparison must be equal along every path to that pair.
This condition ensures that, for every input, both functions perform the same operations on the same values, without requiring loop unrolling.
It also validates attributes already respected by a function's instructions and calls, such as \lstcode{readonly} when nothing writes memory.

Every others is checked by \alive~\cite{lopes2021alive2}, which encodes a pair of functions and their refinement in SMT queries that Z3~\cite{moura2008z3} solves.
For proofs, \itvframework asks \alive only about \emph{loop-free} programs;
\alive's bounded unrolling serves only to search for counterexamples to the original pair.

\subsubsection{Checking Tactics}
\label{ssec:tactics-check}

\itvtactic{check(goal,timeout)} applies \itvtacticrule{Check}, invoking \seqcheck{} first and \alive if needed.
It closes the goal if either checker verifies refinement within the time limit.
A counterexample from \alive or failure from \seqcheck provides feedback to the prover but need not refute the root goal:
the subgoal may admit unreachable states under an imprecise but sound precondition, or result from a valid rewrite that leads to a proof-search dead end.
An \alive timeout usually suggests that further decomposition or rewriting is needed.

\subsubsection{Rewriting Tactics}
\label{ssec:tactics-rewrite}

\itvframework rewrites the source forward, target backward, or both, reducing $S_0 \refbyp{\psi} T_0$ to a chain of refinement obligations:
\[
S_0 \refbyp{\psi} S_1 \refbyp{\psi} \cdots \refbyp{\psi} S_m
\refbyp{\psi} T_n \refbyp{\psi} \cdots \refbyp{\psi} T_1 \refbyp{\psi} T_0.
\]
Each rewrite is verified by trusted checkers locally:
source-side steps establish $\mymodels S_k \refbyp{\psi} S_{k+1}$,
while target-side steps establish $\mymodels T_{k+1} \refbyp{\psi} T_k$.
The remaining obligation, $\myvdash S_m \refbyp{\psi} T_n$, is checked directly or proved through further decomposition and rewriting.
Rewrites expose matching computations, aligning the programs for decomposition.
The soundness of this reduction follows from the transitivity of refinement.

\smalltitle{Verified rewrites}
\itvtactic{rewrite(goal,side,rule)} applies a rewrite rule that has \emph{already} been proven to be a correct refinement under LLVM semantics.
\itvframework uses 26 such rules from the VeIR project~\cite{veir}, which models a subset of LLVM IR in Lean 4 and proves the rules correct.
The prover selects a rule.
The engine directly applies the rule to transform the requested side of the requested goal, without re-checking it.
That is, the $\mymodels$ premise in \itvtacticrule{RwS} or \itvtacticrule{RwT} holds automatically.

\smalltitle{Arbitrary edits}
The previous tactic supports only a limited set of transformations.
\itvtactic{transact(goal,side,edits)} accepts \emph{arbitrary} prover-supplied edits as a single rewrite step.
It checks the $\mymodels$ premise of \itvtacticrule{RwS} or \itvtacticrule{RwT} using \seqcheck{} first, then \alive if needed.
Since most edits are small, the engine first asks for a \emph{context-independent local refinement check}.
It extracts the changed and intervening instructions from $S$ and $S'$ (or $T'$ and $T$) into fresh functions and checks their refinement.
With the surrounding code unchanged, local refinement implies whole-function refinement by preservation of refinement under context: replacing a function body with a refinement preserves refinement in every caller.
If the rewrite relies on facts omitted from the extracted functions, \itvframework gradually adds context on both sides up to a prescribed threshold.
If no check succeeds, it rejects the tactic.
The first step in \Cref{fig:acyclic-example-goal-tree} uses this tactic and succeeds because \lstcode{mul i32 \%y, 8} $\refby$ \lstcode{shl i32 \%y, 3} holds locally.

\smalltitle{Interposition}
Some transformations, such as the combined effects of multiple optimization passes, are too large for a single check.
\itvtactic{interpose(goal,program)} introduces an intermediate program $U$, applying \itvtacticrule{Intp} to split $\myvdash S \refbyp{\psi} T$ into $\myvdash S \refbyp{\psi} U$ and $\myvdash U \refbyp{\psi} T$.
Each subgoal can then be rewritten and decomposed using \itvframework's tactics.

\smalltitle{Unfolding}
\itvtactic{unfold(goal,side,how,header)} rewrites a loop on either side by peeling its first iteration or unrolling its body, replacing the back edge with another body copy.
Repeated applications peel more iterations or further unroll the loop.
Unfoldings preserve every execution's behavior, so the $\mymodels$ premise of \itvtacticrule{RwS} or \itvtacticrule{RwT} holds with \seqcheck.

\subsubsection{Decomposition Tactics}
\label{ssec:tactics-decomp}

\itvframework decomposes $S \refbyp{\psi_1} T$ into corresponding prefixes and suffixes linked by an intermediate assertion $\psi_2$:
$S = S_p \{\psi_2\} S_q$ and $T = T_p \{\psi_2\} T_q$.
As in Hoare logic, $\psi_2$ serves as a postcondition for the prefixes and a precondition for the suffixes.
By compositionality, the proof reduces to three obligations:
\[
\left(S_p \refbyp{\psi_1} \{S_p; \psi_2\}\right)
\land \left(S_p \refbyp{\psi_1} T_p\right)
\land \left(S_q \refbyp{\psi_2} T_q\right).
\]
These establish that the source prefix satisfies $\psi_2$, the target prefix refines the source prefix, and the target suffix refines the source suffix under $\psi_2$.
The first obligation's direction is crucial:
a false LLVM assumption, such as \lstcode{@llvm.assume(i1 false)}, triggers UB.
Placing $\{S_p; \psi_2\}$ on the target side therefore ensures that $\psi_2$ holds whenever $S_p$ has defined behavior.

\smalltitle{Cuts (loop-free)}
\itvtactic{cut(goal,cutpts,asserts,valmap)} decomposes a goal at prover-selected \emph{cut points} using supplied \emph{assertions} as $\psi_2$.
Assertions describe parameter properties or relationships, expressed as attributes such as \lstcode{noundef} and \lstcode{nonnull}, or as LLVM IR predicates.
A cut point is the function entry or a point after an instruction.
As we have illustrated in \Cref{ssec:loop-free-example}, the engine \emph{outlines} the suffixes $S_q$ and $T_q$ into fresh functions sharing the interface \lstcode{@h}, whose parameters represent values read but not defined by the suffixes; \Cref{fig:acyclic-example-decompose} presents examples.
Each function contains the reachable suffix code and $\psi_2$ as preconditions, encoded through attributes or \lstcode{@llvm.assume}.
The prefixes $S_p$ and $T_p$ call \lstcode{@h} at their respective cut points and return its result.
The value map specifies the argument supplied by each prefix for every parameter.

The engine accepts the tactic only after \alive verifies the $\mymodels$ premise of \itvtacticrule{Cut}, establishing that $\psi_2$ holds after the source prefix.
It then creates two subgoals:
the \emph{caller goal} checks that $S_p \refbyp{\psi_1} T_p$;
the \emph{callee goal} checks $S_q \refbyp{\psi_2} T_q$.

\smalltitle{Induction (loops)}
\itvtactic{induct(goal,headers,invariants)} extends \itvtactic{cut} by
expressing a loop recursively and using supplied \emph{loop invariants} $\varphi$ to prove refinement by induction.
The cut point is immediately after the loop header, where an iteration begins.
The prefixes $S_p$ and $T_p$ contain the respective headers and call a declared \emph{function} \lstcode{@h} to begin the first iteration, as we have shown in \Cref{ssec:loop-example}.
The suffixes $S_q$ and $T_q$ instantiate \lstcode{@h} with a shared interface whose parameters represent values read but not defined by the iteration.
Each suffix replaces the transition to the next iteration with another call to \lstcode{@h}.
The invariants are inserted as preconditions before every call and at both suffix entries.
When multiple loops exist, this tactic asks the prover to decompose preceding and enclosing loops first.
Successful induction often requires \itvtactic{unfold} to bring loops on both sides into lockstep.

The engine accepts the tactic only after locally verifying that the invariants hold initially with \seqcheck or \alive, \ie, the $\mymodels$ premise of \itvtacticrule{Induct}.
It then splits the goal into three subgoals proved using \itvframework, or directly with \itvtactic{check} in simple cases:
the caller subgoal, 
the subgoal to show invariants are preserved by each iteration, and
the callee subgoal.

\smalltitle{Cases}
\itvtactic{case(goal,predicate)} applies \itvtacticrule{Case} when refinement holds for different conditions $c$ on different inputs, splitting the goal into subgoals under $\psi \land c$ and $\psi \land \neg c$.
Like assertions, $c$ describes parameter properties or relationships, such as whether a parameter is \lstcode{poison} or how two \lstcode{noundef} parameters compare with each other.

\subsubsection{Other Tactics}
\label{ssec:tactics-others}

\itvtactic{revert(goal,n)} undoes the specified number of most recent tactic applications to a goal, restoring it to its state before the applications.
This allows the prover to backtrack and explore alternative proof strategies.

\subsection{Kernel and the Trusted Base}
\label{ssec:kernel-trustbase}

\smalltitle{Verdict and certificate}
The engine returns \emph{verified} when all leaf goals are closed,
\emph{refuted} when \alive confirms a counterexample to the root goal, or
\emph{unknown} if the prover stops without establishing either result.

For verified or refuted pairs, the engine emits an independently replayable \emph{certificate}.
A verification certificate contains the \emph{proof-derivation tree}, \ie, the final verified goal tree annotated with every rewrite, decomposition, and check, including all programs used.
A refutation certificate contains the original pair and a counterexample.

\smalltitle{Kernel}
The kernel replays a certificate for a source-target pair.
It first checks that the certificate's root matches the supplied pair.
For verification, it traverses the proof-derivation tree to reconstruct each transformation, rerun the required \alive and \seqcheck checks, and confirm that all leaves are closed, following the rules in \Cref{tab:tactics-and-rules}.
For refutation, it validates the counterexample against the original pair.
It is independent of the engine and prover, so neither they nor the analyses proposing facts are trusted.
Because verification invokes \alive only on loop-free obligations, a verified certificate establishes refinement of the original pair, including its loops, under the trusted checkers' LLVM IR semantics.

\smalltitle{Trusted base and implementation}
We implemented \itvframework for LLVM~22.1.
Besides \alive, the trusted base includes \seqcheck{} ($\sim$\commanum{950} lines of C++), the kernel ($\sim$\commanum{1500} lines of Python), and the VeIR rewriter~\cite{veir} with its Lean-proved rules.
Program canonicalization, reinsertion of outlined code, and loop unfolding further add $\sim$\commanum{3200} lines of C++, linked against LLVM for IR parsing, printing, and reconstruction.
The engine ($\sim$\commanum{6200} lines of TypeScript) and \alivepp (\Cref{sec:alivepp}, $\sim$\commanum{3400} lines of TypeScript) remain outside the trusted base.
Their bugs may waste time or cause replay to fail, but cannot produce an incorrect verdict if the trusted base is correct.
We developed them with the assistance of Claude Code, but manually reviewed all generated code and thoroughly tested the implementation.

\section{The Automatic Prover: \alivepp}
\label{sec:alivepp}

\alivepp{} is a push-button prover built on \itvframework.
It accepts a source-target pair in LLVM IR and produces a certificate if it verifies or refutes the pair; otherwise, it returns unknown.

\begin{myalgorithm}[t]
\newcommand{\yes}{{\color{green!60!black} \textbf{\code{V}} \xspace}}
\newcommand{\nop}{{\color{red!70!black} \textbf{\code{R}} \xspace}}
\newcommand{\unk}{{\color{yellow!70!black} \textbf{\code{U}} \xspace}}
\caption{
  \lstcode{-O3}-guided proof search of \alivepp.
  Return $\yes$ for \emph{verified}, $\nop$ for \emph{refuted}, or $\unk$ for \emph{unknown}.
}
\label{alg:search}
\Procedure{\textnormal{\textsc{Prove}}$(g: S \refby T)$}{
  \lIf(\algocomminline{A fast-path check}){$v \gets \itvplaintactic{check}(g,10s); ~ v \in \{\yes, \nop\}$}{
    \Return $v$
  }
  \ForEach{\textnormal{interm. program $S_i \in  \textsc{Optimize}(S,\code{O3})$}}{
    \lForEach{\textnormal{edit $e_j \in \textsc{Diff}(\mathit{src}(g), S_i)$}}{
        \itvplaintactic{transact}$(g, \mathit{src}, e_j)$
    }
    \If(\algocomminline{Some transactions above failed}){$src(g) \neq S_i$}{
        $(g_i, g) \gets \itvplaintactic{interpose}(g, S_i)$
        \algocomm{$g_i: src(g) \refby S_i$ and $g: S_i \refby T$}
    }
  }
  $V \gets \{\textsc{Search}(h) \mymid h \textnormal{ is an open goal} \}$\;
  \Return \leIf{ $V = \{\yes\}$}{
    $\yes$
  }{
    $\unk$
  }
}
\Function{\textnormal{\textsc{Search}}$(g: S \refbyp{\psi} T)$}{
  rewrite $\mathit{src}(g)$ toward $\mathit{tgt}(g)$ via \itvplaintactic{rewrite} and \itvplaintactic{transact}\;
  \lIf(\algocomminline{A fast-path check}){$v \gets \itvplaintactic{check}(g,3s); v = \yes$}{
    \Return $\yes$
  }
  \lElseIf{$v = \nop$}{
    refine $\psi$ and retry fast-check, or return $\unk$
  }
  \ForEach{\textnormal{prioritized cut point $c$ of $g$}}{
    \If{\textnormal{$c$ is at loop headers}}{
      \itvplaintactic{unfold} to align;
      $(g_p, g_q) \gets \itvplaintactic{induct}(g, c, \textsc{Houdini}(g, c))$
    }
    \lElse{
      $(g_p, g_q) \gets \itvplaintactic{cut}(g, c, \textsc{Analyze}(src(g), c))$
    }
    \If(\algocomminline{The above tactic applications are accepted}){$g_p \land g_q$}{
      \If{\textnormal{either $\textsc{Search}(g_q)$ or $\textsc{Search}(g_p)$ not verifies}}{
        revert the cut by $\itvplaintactic{revert}(g, 1)$
      }
      \lElse(\algocomminline{Both subgoals verify}){  
        \Return $\yes$
      }
    }
  }
  \ForEach{\textnormal{predicate $c$ over $src(g)$'s parameters}}{
    $(g_p, g_q) \gets \itvplaintactic{case}(g, c)$\;
    \lIf{$\{\textsc{Search}(g_p), \textsc{Search}(g_q)\} = \{\yes\}$}{
      \Return $\yes$
    }
    \lElse{
      revert the case by $\itvplaintactic{revert}(g, 1)$
    }
  }
  \Return \itvplaintactic{check}$(g,60s)$
  \algocomm{Fall back to a check tactic with a 60\,s time budget}
}
\end{myalgorithm}

\smalltitle{\lstcode{-O3}-guided proof search}
The high-level idea (\Cref{alg:search}) is to rewrite the source toward the target along the \lstcode{-O3} pipeline,
either proving refinement directly or creating subgoals through interposition.
\alivepp{} then uses depth-first search to decompose remaining goals at SMT bottlenecks and loop headers,
leveraging analysis results from the pipeline to synthesize preconditions, invariants, and predicates.

\smalltitle{Rewriting toward the target}
After a 10\,s fast-path \itvtactic{check} (Line~2), \alivepp runs LLVM's \code{-O3} pipeline on $S$, recording intermediate programs $S_1, \dots, S_n$, with $S_0 = S$ (Line~3).
For each transition $S_{i-1} \to S_i$, it computes a longest-common-subsequence diff of basic blocks and instructions, grouping contiguous differences that exclude \lstcode{phi} instructions and terminators into edits (Line~4).
It submits each edit through \itvtactic{transact}, updating the goal's source when local validation succeeds.
If all edits succeed, the source advances to $S_i$.
Otherwise, \alivepp uses \itvtactic{interpose} to split the goal at $S_i$ (Line~6) and continues toward $S_{i+1}$.
The resulting subgoals and the final goal $S_n \refby T$ are handled by further proof search (Line~7).

\smalltitle{Depth-first decomposition}
\alivepp tries inexpensive tactics first to close easy goals and reject unproductive paths early.
It rewrites $src(g)$ toward $tgt(g)$ using pre-verified rules through \itvtactic{rewrite} or diff-based edits through \itvtactic{transact}, then attempts a fast \itvtactic{check} (Line~11).
If the goal remains open, it strengthens the precondition $\psi$ and retries (Line~12), returning unknown if further refinement is impossible.
Next, \alivepp tries prioritized cuts (Line~13), searching the callee goal $g_q$ before the caller goal $g_p$.
If the callee cannot be verified, it backtracks using \itvtactic{revert} (Lines~17--19);
if both subgoals are verified, the current goal $g$ is verified (Line~20).
If no cut succeeds, it tries \itvtactic{case} splits (Lines~21--24), followed by a longer \itvtactic{check} as a final attempt (Line~25).

\smalltitle{Cuts and preconditions}
To shrink SMT queries while preserving source-target alignment, \alivepp prioritizes cuts:
(1) before shared \emph{expensive operations}, including variable-operand multiplication, division, remainder, floating-point operations, and memory accesses;
(2) around unreconciled differences;
(3) at \emph{balanced} points that divide expensive operations evenly; and
(4) at shared basic blocks.
It constructs each cut's value map from the textual diff and analyses of both programs.
Assertions are synthesized \emph{lazily}:
\alivepp first tries $\mathit{true}$ and infers stronger assertions only if a 3\,s \itvtactic{check} leaves the callee goal open (Lines~11--12).
It draws stronger candidates from analysis results in the pipeline (Line~16), including definedness (\lstcode{noundef}), nullness (\lstcode{nonnull}), value ranges (\lstcode{range(i32,a,b)}), known bits, and ScalarEvolution-derived linear relations such as \lstcode{\%l == \%n - \%i}.

\smalltitle{Loops and invariants}
When both sides contain loops, \alivepp starts with the first outermost loop.
It selects the first matched pair of headers (Line~15) and uses ScalarEvolution count recurrences to guide \itvtactic{unfold}:
it unrolls the slower side or peels iterations to align counters whose initial values differ by a constant.
When needed, it first rotates the loop through \itvtactic{transact}.
\alivepp synthesizes loop invariants through \emph{Houdini}~\cite{flanagan2001houdini} (Line~15).
It defines relational templates from ScalarEvolution's linear relations, eliminating the iteration count, and populates them with definedness facts, pairwise integer comparisons, and non-strict bounds derived from loop guards.
Each Houdini round discards candidates that fail at loop entry or are not preserved by one iteration.
The surviving inductive invariant is supplied to \itvtactic{induct} (Line~15).

If the compiler eliminates a constant-bounded source loop, \alivepp peels it beyond its trip count using \itvtactic{transact} and removes the unreachable residual loop using \itvtactic{cut}, yielding straight-line code that requires no induction.

\smalltitle{Cases and predicates}
If no cut succeeds, \alivepp tries comparisons between integer parameters or between a parameter and a constant (Lines~21--24).
It derives predicates from branch conditions, prioritizing those shared by both sides so that each case eliminates a branch in both programs.
Because assuming a comparison with a \lstcode{poison} operand introduces UB,
it first cases on whether any operand lacking \lstcode{noundef} is \lstcode{poison},
then cases on the comparison.
\section{Verification of \texttt{-O3} on Benchmarks}
\label{sec:benchmark}

Our benchmark evaluation addresses three research questions around verifying the intraprocedural middle-end optimizations of the \lstcode{-O3} pipeline:
\begin{enumerate}[label={\bf RQ\arabic*}, leftmargin=2.5\parindent]
    \item How many pairs of a source and its \lstcode{-O3}-optimized target does \alivepp verify compared with \alive and \destiva, and how fast?
    What are \alivepp's failures?
    \item How do time budgets, search limits, and system load affect \alivepp's verification coverage?
    \item How much do rewriting and decomposition each contribute to verification coverage?
\end{enumerate}

\smalltitle{Summary of the evaluation}
Across \nCases{} evaluation pairs from \nPrograms{} real-world C projects,
\alivepp verifies \SimpleHardVerified{} of \nHard{} loop-free pairs (\SimpleHardPct\%),
\SimpleOverAliveFactor$\times$ as many as \alive (\AliveTenVerified{}) and \SimpleOverDestivaFactor$\times$ as many as \destiva (\DestivaVerified{}),
including \SimpleNotEither{} (\SimpleHardUniquePct\%) that neither baseline verifies, plus \SimpleLoopVerified{} of \nLoops{} looping pairs for unbounded iterations (\Cref{ssec:rq1}).
The kernel accepts all \ReplayAccepted{} certificates in a median of \ReplayMedianTime\,s (\ReplayPercent\% of search time).
Larger time budgets and lower system load further increase the number of verified pairs (\Cref{ssec:rq3}).
Finally, rewriting and decomposition are complementary:
disabling either misses \AblationNeither{} of \alivepp's proofs, but either alone matches \destiva's performance on loop-free pairs (\Cref{ssec:rq4}).

\begin{table}[t]
    \centering
    \footnotesize
    \renewcommand{\arraystretch}{0.8}
    \setlength{\tabcolsep}{.4em}
    \caption{
        \textbf{\alivepp verifies \SimpleHardVerified{} loop-free pairs (\SimpleOverAliveFactor$\times$ \alive, \SimpleOverDestivaFactor$\times$ \destiva) and \SimpleLoopVerified{} looping pairs across \nPrograms{} C projects.}
        \texttt{AL2} is \alive and \texttt{DES} is \destiva;
        the two factor columns under \alivepp give its ratio over \texttt{AL2} and \texttt{DES}; ``--'' because \texttt{DES} verifies none.
        Only \alivepp supports loop verification.
    }
    \label{tab:rq1-main}
    \begin{tabular}{lrrrrrrrr}
    \toprule
    & \multicolumn{6}{c}{\bf Loop-Free Pairs}
    & \multicolumn{2}{c}{\bf Pairs with Loops} \\
    \cmidrule(l){2-7}\cmidrule(l){8-9}
    & & & & \multicolumn{3}{c}{\cellcolor{ColorTableBackground}\alivepp} & & {\cellcolor{ColorTableBackground}\alivepp} \\
    \cmidrule{5-7}
    \cmidrule{9-9}
    \bf Project
    & Total
    & \texttt{AL2}
    & \texttt{DES}
    & \cellcolor{ColorTableBackground}\#
    & \cellcolor{ColorTableBackground}\# / {\texttt{AL2}}
    & \cellcolor{ColorTableBackground}\# / {\texttt{DES}}
    & Total
    & \cellcolor{ColorTableBackground}\# \\
    \midrule
    \code{bzip2} & 26 & 1 & 4 & \cellcolor{ColorTableBackground}{\bf 11} & \cellcolor{ColorTableBackground}11.0$\times$ & \cellcolor{ColorTableBackground}2.8$\times$ & 46 & \cellcolor{ColorTableBackground}{\bf 1} \\
\code{gzip} & 15 & 2 & 0 & \cellcolor{ColorTableBackground}{\bf 6} & \cellcolor{ColorTableBackground}3.0$\times$ & \cellcolor{ColorTableBackground}-- & 68 & \cellcolor{ColorTableBackground}{\bf 5} \\
\code{oggenc} & 82 & 8 & {\bf 15} & \cellcolor{ColorTableBackground}{\bf 15} & \cellcolor{ColorTableBackground}1.9$\times$ & \cellcolor{ColorTableBackground}1.0$\times$ & 214 & \cellcolor{ColorTableBackground}{\bf 6} \\
\code{ph7} & 545 & 17 & 205 & \cellcolor{ColorTableBackground}{\bf 260} & \cellcolor{ColorTableBackground}15.3$\times$ & \cellcolor{ColorTableBackground}1.3$\times$ & 381 & \cellcolor{ColorTableBackground}{\bf 11} \\
\code{sqlite3} & 614 & 24 & 77 & \cellcolor{ColorTableBackground}{\bf 149} & \cellcolor{ColorTableBackground}6.2$\times$ & \cellcolor{ColorTableBackground}1.9$\times$ & 635 & \cellcolor{ColorTableBackground}{\bf 28} \\
\code{fiat} & 256 & 12 & 11 & \cellcolor{ColorTableBackground}{\bf 37} & \cellcolor{ColorTableBackground}3.1$\times$ & \cellcolor{ColorTableBackground}3.4$\times$ & 0 & \cellcolor{ColorTableBackground}0 \\
\code{jq} & 339 & 14 & 55 & \cellcolor{ColorTableBackground}{\bf 68} & \cellcolor{ColorTableBackground}4.9$\times$ & \cellcolor{ColorTableBackground}1.2$\times$ & 418 & \cellcolor{ColorTableBackground}{\bf 25} \\
\code{lua} & 347 & 22 & 57 & \cellcolor{ColorTableBackground}{\bf 109} & \cellcolor{ColorTableBackground}5.0$\times$ & \cellcolor{ColorTableBackground}1.9$\times$ & 240 & \cellcolor{ColorTableBackground}{\bf 18} \\
\code{mquickjs} & 170 & 9 & 44 & \cellcolor{ColorTableBackground}{\bf 64} & \cellcolor{ColorTableBackground}7.1$\times$ & \cellcolor{ColorTableBackground}1.5$\times$ & 188 & \cellcolor{ColorTableBackground}{\bf 11} \\
\code{quickjs} & 646 & 47 & 148 & \cellcolor{ColorTableBackground}{\bf 222} & \cellcolor{ColorTableBackground}4.7$\times$ & \cellcolor{ColorTableBackground}1.5$\times$ & 668 & \cellcolor{ColorTableBackground}{\bf 13} \\
\midrule
\bf Total & 3{,}040 & 156 & 616 & \cellcolor{ColorTableBackground}{\bf 941} & \cellcolor{ColorTableBackground}6.0$\times$ & \cellcolor{ColorTableBackground}1.5$\times$ & 2{,}858 & \cellcolor{ColorTableBackground}{\bf 118} \\
 
    \bottomrule
    \end{tabular}
\end{table}

\subsection{Experimental Setup}
\label{ssec:benchmark-setups}

\smalltitle{\nPrograms{} real-world projects}
We evaluate LLVM's \lstcode{-O3} on a benchmark of \nPrograms{} real-world C projects spanning databases, interpreters, compression, audio encoding, cryptography, and JSON processing.
We inherit all six projects used to evaluate \destiva~\cite{mikek2026destiva} (five of which also evaluated \alive~\cite{lopes2021alive2}):
\code{bzip2}, \code{gzip}, \code{oggenc}, \code{ph7}, \code{sqlite3}, and \code{fiat}.
We add four from \texttt{llvm-opt-benchmark}~\cite{llvmoptbench}:
\code{jq}, \code{lua}, \code{mquickjs}, and \code{quickjs}.

The \nPrograms{} projects have a total of \nTotal{} source-target pairs: \nAcyclic{} loop-free pairs and \nLoops{} pairs containing loops.
For each pair, the source is a function compiled without optimization, and the target is the same function optimized at \lstcode{-O3}.
Because inter-procedural optimizations are outside the scope of all three validators, we optimize each function in isolation.
To ensure that all tools check identical pairs, we generate all targets using \destiva's LLVM build, which \destiva instruments to facilitate its validation.
We also strip type-based alias analysis metadata from the targets because \alive rejects it.

\smalltitle{\nCases{} evaluation pairs}
Neither \alivepp nor \destiva aims to replace \alive.
Instead, both build on \alive to scale TV to complex code in real-world systems.
On the \nAcyclic{} loop-free pairs, a one-minute \alive check on our evaluation machine---a typical budget used by LLVM developers for local checks---times out on \nHard{}.
We therefore focus on these \nHard{} loop-free pairs and additionally evaluate only \alivepp on all \nLoops{} pairs containing loops, since neither baseline supports unbounded loop verification.
These constitute \nCases{} evaluation pairs, which we refer to as \emph{all pairs} below; the ``Total'' columns of \Cref{tab:rq1-main} report the breakdown per project.

\smalltitle{Other settings}
We run validation on an \emph{evaluation machine} with Ubuntu~22.04 and a 64-core AMD Ryzen Threadripper 3990X.
We replay certificates on a separate \emph{replay machine} with Ubuntu~24.04 and an 8-core Intel Core i7-9700K.
By default, the evaluation processes 64 pairs concurrently per tool.
For \alivepp, we use the default search limits: 16 decompositions per goal, 4 loop unfoldings, and unlimited rewrites.
We enable \lstcode{--disable-undef-input} for \alive and \destiva.

\subsection{RQ1: Effectiveness and Comparisons}
\label{ssec:rq1}

We compare \alivepp with \alive and \destiva on the \nHard{} loop-free pairs and evaluate \alivepp on the \nLoops{} pairs with loops.
Following prior evaluations of both baselines, we give each tool 600\,s per pair, a budget typically considered acceptable by LLVM developers for validating two functions.

\smalltitle{\alivepp outperforms \alive and \destiva by \SimpleOverAlivePct\% and \SimpleOverDestivaPct\%, respectively}
As \Cref{tab:rq1-main} shows,
across all \nCases{} pairs, \alivepp verifies \SimpleVerified{} (\SimpleVerifiedPct\%).
For the \nHard{} loop-free pairs, \alivepp exceeds both baselines on 19 out of 20 comparisons, and matches \destiva for the remaining \code{oggenc}:
\alivepp verifies \SimpleHardVerified{} (\SimpleHardPct\%), \SimpleOverAliveFactor$\times$ \alive's count when giving ten minutes (\AliveTenVerified{}, \AliveTenPct\%) and \SimpleOverDestivaFactor$\times$ \destiva's (\DestivaVerified{}, \DestivaPct\%).

On pairs with loops that neither baseline supports, \alivepp proves \SimpleLoopVerified{} of \nLoops{}
(\SimpleLoopPct\%) for every iteration count: \LoopsInduction{} by induction and \LoopsPeeled{} by unfolding, rewriting, and cutting (\Cref{sec:alivepp}).
\LoopsSimpleProved{} of these proofs cover functions with a single non-nested, non-vectorized loop.
While \itvframework's tactics can handle nested and vectorized loops in principle, \alivepp's heuristics fail to prove any nested loops in this evaluation.

\alivepp refutes \SimpleRefuted{} pairs,
both false alarms due to \alive's incorrect modeling of LLVM's memory model.
One arises from a strict interpretation of the \lstcode{initializes} attribute for aliasing pointers;
the other, now fixed, allows an external call to return the address of an unescaped stack slot.
We study the two cases in \Cref{app:case-study} of the appendix.
\destiva also refutes \DestivaRefuted{} pairs,
but we found that these reports are due to its incorrect local checks that lack sufficient context.
In fact, \alive and \alivepp verify \DestivaRefutedVerified{} of them, with the rest unknown.

\begin{figure}[tb]
  \centering
  \begin{minipage}[c]{0.42\columnwidth}
    \centering
    \includegraphics[width=\linewidth]{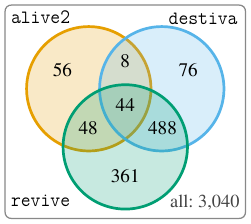}
  \end{minipage}\hfill
  \begin{minipage}[c]{0.555\columnwidth}
    \centering
    \vspace{10pt}
    \caption{%
      \textbf{\alivepp uniquely verifies \SimpleNotEither{} loop-free pairs},
      out of \HardVerifiedAny{} pairs verified by at least one tool.
      \alivepp fails to verify \LostCases{} functions that \alive or \destiva can prove, most due to limitations in its search heuristics.
    }
    \label{fig:rq1-venn}
  \end{minipage}
\end{figure}

\smalltitle{\SimpleAllUniquePct\% of \alivepp's proofs are verified by neither baseline}
As \Cref{fig:rq1-venn} shows, \SimpleNotEither{} (\SimpleHardUniquePct\%) of \alivepp's \SimpleHardVerified{} loop-free proofs are verified by neither \alive nor \destiva.
Including its \SimpleLoopVerified{} unbounded loop proofs, \SimpleAllUniquePct\% of all \SimpleVerified{} pairs proved by \alivepp are beyond the capability of both baselines.

\begin{figure}[tb]
  \centering
  \begin{subfigure}[b]{0.55\columnwidth}
    \centering
    \includegraphics[width=\textwidth]{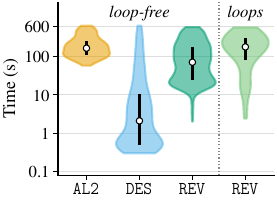}
    \caption{Verification time.}
    \label{fig:rq1-time-violin}
  \end{subfigure}\hfill
  \begin{subfigure}[b]{0.44\columnwidth}
    \centering
    \includegraphics[width=\textwidth]{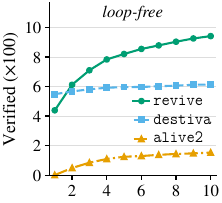}
    \caption{Cumulative pairs.}
    \label{fig:rq1-time-trend}
  \end{subfigure}
  \caption{%
    \textbf{\alivepp is faster than \alive and provides trust that \destiva lacks.}
    (a) shows percentiles of verification time, together with the distribution of verified pairs.
    (b) shows the cumulative number of verified pairs over time.
  }
  \label{fig:rq1-timing}
\end{figure}

\smalltitle{On shared pairs, \alivepp is faster than \alive and provides trust that \destiva lacks}
As shown in \Cref{fig:rq1-time-violin}, \alivepp's median search time is \SimpleHardMedianTime\,s for verified loop-free pairs and \SimpleLoopMedianTime\,s for verified looping pairs, compared with \AliveTenMedianTime\,s for \alive and \DestivaMedianTime\,s for \destiva.
On the \SharedAliveTen{} pairs verified by both \alivepp and \alive, \alivepp achieves a median speedup of $\SpeedupAliveTen\times$.
On the \SharedDestiva{} pairs shared with \destiva, it takes a median of \RatioDestiva$\times$ as long: \alivepp searches for and certifies every rewrite and precondition rather than trusting unverified compiler analyses.
Over time (\Cref{fig:rq1-time-trend}), both \alive and \destiva largely converge within the first few minutes, whereas \alivepp overtakes \destiva within two minutes and continues climbing steadily through minute~10 as decomposition and backtracking keep discovering new proofs.

\smalltitle{The kernel accepts every certificate in a median of \ReplayMedianTime\,s}
On the replay machine, the standalone ITV kernel accepts all \ReplayProofsAccepted{} proofs and both refutations.
Replay follows only the recorded proof-derivation tree, requiring a median of \ReplayMedianTime\,s (\ReplayPercent\% of search time);
90\% finish within \ReplayNinetyTime\,s.
The slowest replay, \code{sqlite3}'s \lstcode{sqlite3VdbeSwap}, takes \ReplayMaxTime\,s after a \ReplayMaxSearchTime\,s search because one \alive check takes about 600\,s on the lower-performance replay machine.
\Cref{fig:rq1-kernel-replay} in the appendix shows the search and replay time distributions for each case.

\smalltitle{Rewriting is the most frequently used tactic}
Across \alivepp's \SimpleVerified{} proof certificates, nearly every proof uses rewriting:
\ProofsRewriteOnly{} use rewriting without decomposition, \ProofsCutAndRewrite{} combine both, and \ProofsCheckOnly{} close directly.
Decomposition and verified preconditions also enable proofs beyond monolithic SMT:
\ProofsCut{} proofs decompose a goal (including \LoopsInduction{} using induction), and \ProofsStrengthened{} verify preconditions.
\Cref{tab:rq1-tactics} in the appendix summarizes the breakdown of successful tactic applications.
We isolate the contributions of rewriting and decomposition through an ablation study in \Cref{ssec:rq4}.

\smalltitle{Most missed baseline proofs reflect search limitations, not limitations of \itvframework}
Most unknown results exhaust time (\SimpleOutOfTimePct\%) or search budgets (\SimpleOutOfSearchPct\%);
others encounter unsupported IR features or \lstcode{undef}, which our model excludes (\Cref{ssec:assumptions}).
Of the \LostCases{} loop-free pairs verified only by a baseline, \LostSupport{} reflect our implementation limitations in IR-support features and \LostRefuted{} stems from one of the two bugs of \alive.
The remaining \LostSearched{} (\LostSearchedPct\%) point to search heuristics and budgets rather than fundamental limitations of \itvframework, suggesting broader context for rewrite checks, better cut selection, and fairer goal scheduling.
These improvements need not enlarge the trusted base because \itvframework separates search from checking.
\Cref{app:eval-benchmark} in the appendix provides details.

\begin{figure*}[t]
  \centering
  \begin{subfigure}[b]{0.33\textwidth}
    \centering
    \includegraphics[width=\textwidth]{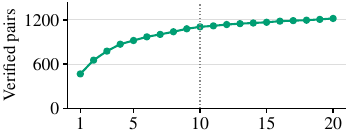}
    \caption{Time budget (min).}
    \label{fig:rq3-time}
  \end{subfigure}\hfill
  \begin{subfigure}[b]{0.31\textwidth}
    \centering
    \includegraphics[width=\textwidth]{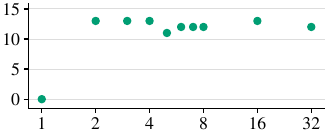}
    \caption{Search budget ($\times$ baseline).}
    \label{fig:rq3-search}
  \end{subfigure}\hfill
  \begin{subfigure}[b]{0.33\textwidth}
    \centering
    \includegraphics[width=\textwidth]{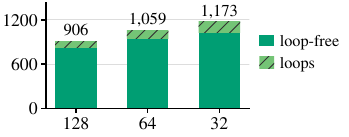}
    \caption{System load (concurrent pairs).}
    \label{fig:rq3-load}
  \end{subfigure}
  \caption{%
    \textbf{More time, larger search budgets, and lower system load yield more verified pairs.}
    In each of the three experiments, only the factor of interest is varied, while all other factors are held the same as \Cref{ssec:rq1}.
  }
  \label{fig:rq3-scaling}
\end{figure*}

\subsection{RQ2: Sensitivity to Resource Limits}
\label{ssec:rq3}

The previous failure analysis indicates that most unknowns result from exhausted time or search budgets.
In this experiment, we investigate whether larger budgets improve \alivepp's coverage and how system load affects verification.

\smalltitle{More time verifies more pairs}
We first double the time budget to 20\,min for the \TimeRerunCases{} timed-out pairs:
it verifies \TimeRerunVerified{} additional pairs.
The number of verified pairs increases over time, as shown by the cumulative coverage in \Cref{fig:rq3-time}, where a pair is counted as verified if either the original run (\Cref{ssec:rq1}) or this rerun verifies it.
The plot suggests that longer runs could further improve coverage, but we did not extend them because a 20-minute per-pair budget already strains practicality for local developer checks.
Interestingly, we find that of the additional pairs, only \TimeRerunAfterTen{} require more than ten minutes; the remaining \TimeRerunWithinTen{} verify within the original time limit.
This variation may reflect the sensitivity of \alivepp to system load, motivating the following experiment.

\smalltitle{Lower system load verifies more pairs}
To assess the effect of system load, we rerun all \nCases{} pairs processing 32 and 128 pairs concurrently (0.5$\times$ and 2$\times$ the original concurrency).
These settings verify \CoresTwoVerified{} and \CoresHalfVerified{} pairs, respectively, compared with \SimpleVerified{} at 64 concurrent runs (\Cref{fig:rq3-load}).
Lower load improves coverage by making more computational resources available to each run within its time budget.

\smalltitle{Larger search budgets yield uneven gains}
Finally, increasing search limits to $2\times$--$32\times$ their defaults verifies between \MovesFewest{} and \MovesMost{} additional pairs among the \MovesCases{} that previously exhausted search (\Cref{fig:rq3-search}).
Gains are not proportional to the increase, with doubling yielding the best coverage among the tested settings.
This is because search limits apply per goal rather than to the total run, unlike the time budget: exploring one goal further can leave less time for alternative proof paths.
Larger limits therefore do not consistently improve coverage.

\begin{figure}[tb]
  \centering
  \begin{minipage}[c]{.535\columnwidth}
    \centering
    \includegraphics[width=\linewidth]{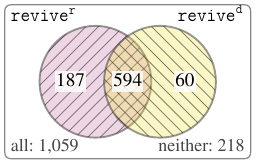}      
  \end{minipage}\hfill
  \begin{minipage}[c]{.455\columnwidth}
    \centering
    \vspace{10pt}
    \caption{%
      \textbf{Rewriting (\alivepprewrite) and decomposition (\aliveppdecomp) complement each other}.
      Neither proves \AblationNeither{} of \alivepp's \AblationCases{} proofs;
      their combination is more capable.
    }
    \label{fig:rq4-ablation}
  \end{minipage}
\end{figure}

\subsection{RQ3: Ablation Study}
\label{ssec:rq4}

We assess the contributions of rewriting and decomposition using two restricted configurations:
(1) \aliveppdecomp retains \itvtactic{unfold} but disables all other rewriting tactics; and
(2) \alivepprewrite disables \itvtactic{unfold} and all decomposition tactics.
We enforce these restrictions in \alivepp and evaluate both configurations on all \SimpleVerified{} verified cases.

\smalltitle{Rewriting alone verifies more pairs, but decomposition handles loops}
\alivepprewrite verifies \NoCutVerified{} pairs, more than \aliveppdecomp, but none contain loops.
\aliveppdecomp verifies \NoRewriteVerified{} pairs:
\NoRewriteLoop{} with loops and \NoRewriteHard{} without.
On loop-free pairs, both outperform \destiva (\DestivaVerified{}), without compiler instrumentation or unverified analyses.
Because the evaluation includes only verified pairs, \NoRewriteHard{} is a lower bound on the number of pairs \aliveppdecomp and \alivepprewrite could verify among all loop-free pairs.

\smalltitle{Rewriting and decomposition complement each other}
Neither restricted configuration verifies the same \AblationNeither{} pairs that full \alivepp verifies; \AblationLoopNeither{} of these contain loops.
On pairs where a restricted configuration succeeds, it is faster than \alivepp:
the median runtime ratio relative to the full search is \NoCutRatio{} for \alivepprewrite and \NoRewriteRatio{} for \aliveppdecomp.

\section{Verification of \texttt{-O3} on Linux and QEMU}
\label{sec:rq5}
\label{sec:systems}

The results in \Cref{sec:benchmark} show that \itvframework and \alivepp are promising on benchmarks.
We now attempt to verify the intraprocedural middle-end optimizations of \lstcode{-O3} on Linux and QEMU, two widely deployed most critical systems.

We use Linux~v7.2-rc6 and QEMU~v11.1.0, containing \LinuxFunctions{} and \QemuFunctions{} functions, respectively, and optimize each function in isolation at \lstcode{-O3} with LLVM~22.1.
Because \itvframework inherits \alive's IR support, we exclude loop-free functions that \alive rejects due to unsupported features, such as inline assembly.
This leaves \LinuxInScope{} \emph{in-scope} functions for Linux (\LinuxInScopeAcyclic{} loop-free and \LinuxLoops{} with loops) and \QemuInScope{} for QEMU (\QemuInScopeAcyclic{} loop-free and \QemuLoops{} with loops).
We run only \alivepp with 10 minutes to focus on end-to-end verification at system scale; \Cref{sec:benchmark} already compares it with \alive and \destiva.
\Cref{tab:rq5-main} shows the verification results.

\begin{table}[t]
    \centering
    \footnotesize
    \caption{
      \textbf{\alivepp verifies \LinuxVerifiedPct\% of Linux's and \QemuVerifiedPct\% of QEMU's \lstcode{-O3}-optimized functions}.
      ``T.'', ``S.'', and ``V.'' denote total, in-scope, and verified functions.
      \Cref{tab:rq5-linux-subsystems,tab:rq5-qemu-subsystems} in the appendix display the breakdown across their subsystems.
    }
    \label{tab:rq5-main}
    \renewcommand{\arraystretch}{0.8}    \setlength{\tabcolsep}{.2em}
    \begin{tabular}{lrrrrrrrrr}
    \toprule
    &
    & \multicolumn{3}{c}{\bf Loop-Free}
    & \multicolumn{2}{c}{\bf With Loops}
    & \multicolumn{3}{c}{\bf Verified} \\
    \cmidrule(lr){3-5}\cmidrule(lr){6-7}\cmidrule(l){8-10}
    \bf System
    & \bf Total
    & Total & Scoped & V.
    & Total & V.
    & \# & \%S. & \%T. \\
    \midrule
    Linux & 202{,}509 & 185{,}606 & 60{,}630 & 57{,}449 & 16{,}903 & 36 & 57{,}485 & 74.1 & 28.4 \\
QEMU & 86{,}905 & 75{,}721 & 60{,}095 & 55{,}076 & 11{,}184 & 743 & 55{,}819 & 78.3 & 64.2 \\
 
    \bottomrule
    \end{tabular}
\end{table}

\smalltitle{Linux: \LinuxVerified{} verified (\LinuxVerifiedPct\% overall, \LinuxInScopeVerifiedPct\% in scope)}
\alivepp verifies \lstcode{-O3} refinement for \LinuxVerified{} functions:
\LinuxVerifiedPct\% overall, \LinuxInScopeVerifiedPct\% in scope, \LinuxInScopeAcyclicVerifiedPct\% of in-scope loop-free functions, and \LinuxSimpleLoopPct\% of looping functions.
Verified functions span major kernel subsystems such as
the networking stack (\LinuxSubNet{}, \LinuxSubNetPct\%),
GPU drivers (\LinuxSubGpu{}, \LinuxSubGpuPct\%),
filesystems (\LinuxSubFs{}, \LinuxSubFsPct\%),
the core kernel (\LinuxSubKernel{}, \LinuxSubKernelPct\%), and
memory management (\LinuxSubMm{}, \LinuxSubMmPct\%).
The cryptographic API has the highest verification rate among the largest subsystems (\LinuxSubCrypto{}, \LinuxSubBestPct\%).
The entire verification takes \LinuxTotalHours{} CPU hours in total (about \LinuxElapsedHours{} hours across 64 cores).

\smalltitle{QEMU: \QemuVerified{} verified (\QemuVerifiedPct\% overall, \QemuInScopeVerifiedPct\% in scope)}
\alivepp verifies \QemuVerified{} functions:
\QemuVerifiedPct\% overall, \QemuInScopeVerifiedPct\% in scope, \QemuInScopeAcyclicVerifiedPct\% of in-scope loop-free functions, and \QemuSimpleLoopPct\% of looping functions.
Unlike the benchmark results (\Cref{ssec:rq1}), these include \QemuLoopsVectorProved{} functions with loops vectorized by \lstcode{-O3} and \QemuLoopsManyProved{} with multiple loops, but none with nested loops;
we present such an example in \Cref{app:case-study} of the appendix.
Verified functions span major QEMU subsystems such as
ARM (\QemuSubArm{}, \QemuSubArmPct\%) and x86 (\QemuSubXeightysix{}, \QemuSubXeightysixPct\%) CPU emulation,
network (\QemuSubHwNet{}, \QemuSubHwNetPct\%) and virtio (\QemuSubVirtio{},
\QemuSubVirtioPct\%) device models,
and block storage (\QemuSubBlock{}, \QemuSubBlockPct\%).
The highest verification rate among subsystems occurs in miscellaneous device models (\QemuSubHwMisc{}, \QemuSubBestPct\%).
Verification takes \QemuTotalHours{} CPU hours in total (about \QemuElapsedHours{} hours across 64 cores).

\smalltitle{A one-minute cap retains \QemuMinuteTotalKeptPct\% of proofs}
Most compute time is spent on runs that yield no proof.
Successful runs account for only \LinuxTotalProofHours{} of \LinuxTotalHours{} CPU hours (\LinuxTotalProofHoursPct\%) in Linux and \QemuTotalProofHours{} of \QemuTotalHours{} CPU hours (\QemuTotalProofHoursPct\%) in QEMU.
Reducing the per-function budget from ten minutes to one retains \LinuxMinuteTotalVerified{} functions in Linux
(\LinuxMinuteVerifiedPct\% overall, \LinuxMinuteInScopeVerifiedPct\% in scope; \LinuxMinuteTotalKeptPct\% of all verified functions and \LinuxProofsWithinMinutePct\% of \alivepp's proofs) and
\QemuMinuteTotalVerified{} in QEMU
(\QemuMinuteVerifiedPct\% overall, \QemuMinuteInScopeVerifiedPct\% in scope; \QemuMinuteTotalKeptPct\% of all verified functions and \QemuProofsWithinMinutePct\% of \alivepp's proofs).
This reduces compute cost by \LinuxMinuteCostSavePct\% for Linux, to \LinuxMinuteTotalHours{} CPU hours (\LinuxMinuteElapsedHours{} wall-clock hours), and by \QemuMinuteCostSavePct\% for QEMU, to \QemuMinuteTotalHours{} CPU hours (\QemuMinuteElapsedHours{} wall-clock hours).
However, a one-minute cap may hurt loop proofs, keeping only \LinuxInductionWithinMinutePct\% (Linux) and \QemuInductionWithinMinutePct\% (QEMU) of proofs by induction.

\smalltitle{\alive verifies most functions rapidly, while \alivepp closes the hardest gap}
Further investigation of each \alivepp run finds that
the first \itvtactic{check} tactic application (Line~2 of \Cref{alg:search}) already accounts for the majority of verified functions:
\LinuxAliveSharePct\% for Linux and \QemuAliveSharePct\% for QEMU,
in a median of \LinuxAliveMedianTime\,s (90\% within \LinuxAliveNinetyTime\,s) on Linux and \QemuAliveMedianTime\,s (90\% within \QemuAliveNinetyTime\,s) on QEMU.
This is because large codebases contain many relatively small loop-free functions that can be verified by \alive directly.
However, monolithic SMT stalls on complex functions and cannot verify unbounded loops.
The remaining procedure of \alivepp (Lines~3--25 of \Cref{alg:search}) closes this challenging gap by rewriting and decomposition:
it adds \LinuxSimpleVerified{} proofs in Linux (\LinuxSimpleSharePct\%) and \QemuSimpleVerified{} in QEMU (\QemuSimpleSharePct\%).

\smalltitle{Toward verified \lstcode{-O3}}
Together with \Cref{sec:benchmark}, these results show that
\alivepp, built on \itvframework, scales to tens of thousands of functions in real-world critical projects including Linux and QEMU under \lstcode{-O3}'s intraprocedural optimizations, providing a foundation for full-pipeline verification of \lstcode{-O3} in the future.
\section{Discussion}
\label{sec:discussion}

\smalltitle{Limitations}
Although LLVM is removing \lstcode{undef}, \SimpleOutOfScope{} of our cases still encounter it.
\itvframework's implementation also lacks support for some IR features;
\eg, inline assembly accounts for most out-of-scope Linux functions.
Moreover, \itvframework's loop support is complete in principle but preliminary in practice:
\alivepp fails to verify nested loops in our evaluation; other loop-related optimizations may pose similar challenges.
To address these challenges, we are adding pre-verified loop rewrite rules to \itvtactic{rewrite}.
Finally, our experiments cover only intra-procedural, middle-end LLVM IR optimizations at \lstcode{-O3}.
Validating an entire \lstcode{-O3} build also requires covering inter-procedural optimizations and front-end and back-end code generation.
These extensions are beyond this paper's scope but are important future work toward \emph{verified \lstcode{-O3}}.

\smalltitle{Threats to validity}
\Cref{ssec:rq3} shows that \alivepp is sensitive to system load.
To remove load-related variance, we repeat the main comparison (\Cref{ssec:rq1}) twice;
\Cref{app:eval-benchmark} in the appendix provides details.
In summary, verified counts vary slightly (\alive: $\pm2$, \destiva: $+2$, \alivepp: $+7$), but the main findings remain consistent:
\alivepp verifies $\sim$500\% more loop-free pairs than \alive, with faster verification on shared pairs, and $\sim$50\% more than \destiva, with independently checkable certificates.
\section{Related Work}

\smalltitle{Translation validation}
TV originated with Pnueli \etal~\cite{pnueli1998translation}, extending to optimizing C compilers~\cite{necula2000translation} and loop transformations~\cite{zuck2005loops}.
For LLVM, \toolname{alive} validates peephole optimizations with SMT~\cite{lopes2015alive}, and \alive supports bounded validation~\cite{lopes2021alive2}.
Extensions target MLIR~\cite{bang2022mlirtv}, AArch64~\cite{berger2025armtv}, and others~\cite{jelvani2026locally}.
LLMs also construct Lean proofs~\cite{liao2026trivet}, guide counterexample search~\cite{wang2025enhancing}, and propose \alive-checked vectorizations~\cite{taneja2025llmvectorizer}.
Closest to our work, \destiva~\cite{mikek2026destiva} uses compiler instrumentation to isolate modified code and validates loop-free code while trusting LLVM analyses.
In contrast, \itvframework verifies rewrites and decompositions proposed by an untrusted prover, including their analysis-derived preconditions.
\alivepp's backtracking search verifies over 50\% more loop-free cases than \destiva, with replayable certificates.
Other TV approaches use value-graph normalization~\cite{tristan2011evaluating}, equality saturation~\cite{stepp2011equality}, simulation~\cite{kasampalis2021keq}, or optimizer-generated proofs checked by a verified validator~\cite{kang2018crellvm}.
TV has also been applied to binary lifters\cite{dasgupta2020lifters} and seL4 compilation~\cite{sewell2013seL4tv}.

\smalltitle{Equivalence checking}
For well-defined source programs, refinement reduces to equivalence.
Equivalence checkers split simulation proofs at program points~\cite{feng2005cutpoints}, using static product programs~\cite{barthe2011product}, counterexample-guided correlation~\cite{gupta2020counter}, or dynamic executions~\cite{churchill2019alignment} to align programs.
These techniques could guide \alivepp's search,
but \itvframework provides the orthogonal foundation of checked rewrite and decomposition tactics.
\toolname{Volta} checks PTX equivalence with SMT~\cite{dubey2026volta}, while \toolname{HEC} uses equality saturation for MLIR~\cite{yin2025hec}.

\smalltitle{Compiler verification}
CompCert is a verified C compiler in Rocq~\cite{leroy2009compcert}, with later work covering assembly peephole optimizations~\cite{mullen2016peek}.
Vellvm mechanizes LLVM semantics~\cite{zhao2012vellvm}, while parameterized equivalence verifies optimization rules over program families~\cite{kundu2009parameterized}.
Lean-MLIR~\cite{bhat2024peephole} and VeIR~\cite{veir} support verified MLIR compilation.
\itvframework uses rewrite rules from VeIR's LLVM dialect in \itvtactic{rewrite}.

\section{Conclusion}
\label{sec:conclusion}

This paper takes a first step toward verified \lstcode{-O3}.
We reformulate TV into checked proof search through \itvframework, separating untrusted search from trusted checking via verifiable rewriting and decomposition.
Our prover \alivepp also verifies tens of thousands of \lstcode{-O3}-optimized Linux and QEMU functions.
Emerging work uses AI agents as compilers or optimizers~\cite{cummins2024llmcompiler,taneja2025llmvectorizer,fang2026veriopt,wang2025javart,costa2026aicompilercompilingtriton}, potentially applying optimizations more aggressive than \lstcode{-O3}.
\itvframework provides a foundation for validating these agentic optimizers and for using agents in proof construction for such optimized code:
agents can serve as untrusted provers, proposing tactics for \itvframework to check.

\section*{Acknowledgments}

This work was partially supported by a research award from the Hasler Foundation, which we appreciate and acknowledge.
Cong Li and Shaohua Li are the corresponding authors.



\balance
\bibliographystyle{plain}
\bibliography{main}

@inproceedings{yang2011csmith,
  author    = {Yang, Xuejun and Chen, Yang and Eide, Eric and Regehr, John},
  title     = {Finding and understanding bugs in {C} compilers},
  booktitle = {Proceedings of the 32nd ACM SIGPLAN Conference on Programming Language Design and Implementation},
  series    = {PLDI '11},
  year      = {2011},
  doi       = {10.1145/1993498.1993532}
}

@inproceedings{le2014emi,
  author    = {Le, Vu and Afshari, Mehrdad and Su, Zhendong},
  title     = {Compiler validation via equivalence modulo inputs},
  booktitle = {Proceedings of the 35th ACM SIGPLAN Conference on Programming Language Design and Implementation},
  series    = {PLDI '14},
  year      = {2014},
  doi       = {10.1145/2594291.2594334}
}

@article{chopra2026reify,
  author  = {Chopra, Kavya and Li, Cong and Sotiropoulos, Thodoris and Su, Zhendong},
  title   = {Semantic reification: A new paradigm for random program generation},
  journal = {Proc. ACM Program. Lang.},
  volume  = {10},
  number  = {PLDI},
  year    = {2026},
  doi     = {10.1145/3808268}
}

@inproceedings{pnueli1998translation,
  author    = {Pnueli, Amir and Siegel, Michael and Singerman, Eli},
  title     = {Translation validation},
  booktitle = {Proceedings of the 4th International Conference on Tools and Algorithms for Construction and Analysis of Systems},
  series    = {TACAS '98},
  year      = {1998}
}

@inproceedings{necula1996safe,
  author    = {Necula, George C. and Lee, Peter},
  title     = {Safe kernel extensions without run-time checking},
  booktitle = {Proceedings of the Second USENIX Symposium on Operating Systems Design and Implementation},
  series    = {OSDI '96},
  year      = {1996},
  doi       = {10.1145/238721.238781}
}

@inproceedings{necula1997pcc,
  author    = {Necula, George C.},
  title     = {Proof-carrying code},
  booktitle = {Proceedings of the 24th ACM SIGPLAN-SIGACT Symposium on Principles of Programming Languages},
  series    = {POPL '97},
  year      = {1997},
  doi       = {10.1145/263699.263712}
}

@inproceedings{necula2000translation,
  author    = {Necula, George C.},
  title     = {Translation validation for an optimizing compiler},
  booktitle = {Proceedings of the ACM SIGPLAN 2000 Conference on Programming Language Design and Implementation},
  series    = {PLDI '00},
  year      = {2000},
  doi       = {10.1145/349299.349314}
}

@article{zuck2005loops,
  author  = {Zuck, Lenore and Pnueli, Amir and Goldberg, Benjamin and Barrett, Clark and Fang, Yi and Hu, Ying},
  title   = {Translation and run-time validation of loop transformations},
  journal = {Form. Methods Syst. Des.},
  year    = {2005},
  doi     = {10.1007/s10703-005-3402-z},
}

@inproceedings{lopes2015alive,
  author    = {Lopes, Nuno P. and Menendez, David and Nagarakatte, Santosh and Regehr, John},
  title     = {Provably correct peephole optimizations with {Alive}},
  booktitle = {Proceedings of the 36th ACM SIGPLAN Conference on Programming Language Design and Implementation},
  series    = {PLDI '15},
  year      = {2015},
  doi       = {10.1145/2737924.2737965}
}

@inproceedings{lopes2021alive2,
  author    = {Lopes, Nuno P. and Lee, Juneyoung and Hur, Chung-Kil and Liu, Zhengyang and Regehr, John},
  title     = {{Alive2}: Bounded translation validation for {LLVM}},
  booktitle = {Proceedings of the 42nd ACM SIGPLAN International Conference on Programming Language Design and Implementation},
  series    = {PLDI '21},
  year      = {2021},
  doi       = {10.1145/3453483.3454030},
}

@inproceedings{lee2017taming,
  author    = {Lee, Juneyoung and Kim, Yoonseung and Song, Youngju and Hur, Chung-Kil and Das, Sanjoy and Majnemer, David and Regehr, John and Lopes, Nuno P.},
  title     = {Taming undefined behavior in {LLVM}},
  booktitle = {Proceedings of the 38th ACM SIGPLAN Conference on Programming Language Design and Implementation},
  series    = {PLDI '17},
  year      = {2017},
  doi       = {10.1145/3062341.3062343}
}

@inproceedings{tristan2011evaluating,
  author    = {Tristan, Jean-Baptiste and Govereau, Paul and Morrisett, Greg},
  title     = {Evaluating value-graph translation validation for {LLVM}},
  booktitle = {Proceedings of the 32nd ACM SIGPLAN Conference on Programming Language Design and Implementation},
  series    = {PLDI '11},
  year      = {2011},
  doi       = {10.1145/1993498.1993533}
}

@inproceedings{stepp2011equality,
  author    = {Stepp, Michael and Tate, Ross and Lerner, Sorin},
  title     = {Equality-based translation validator for {LLVM}},
  booktitle = {Proceedings of the 23rd International Conference on Computer Aided Verification},
  series    = {CAV '11},
  year      = {2011}
}

@inproceedings{kang2018crellvm,
  author    = {Kang, Jeehoon and Kim, Yoonseung and Song, Youngju and Lee, Juneyoung and Park, Sanghoon and Shin, Mark Dongyeon and Kim, Yonghyun and Cho, Sungkeun and Choi, Joonwon and Hur, Chung-Kil and Yi, Kwangkeun},
  title     = {{CreLLVM}: Verified credible compilation for {LLVM}},
  booktitle = {Proceedings of the 39th ACM SIGPLAN Conference on Programming Language Design and Implementation},
  series    = {PLDI '18},
  year      = {2018},
  doi       = {10.1145/3192366.3192377}
}

@inproceedings{churchill2019alignment,
  author    = {Churchill, Berkeley and Padon, Oded and Sharma, Rahul and Aiken, Alex},
  title     = {Semantic program alignment for equivalence checking},
  booktitle = {Proceedings of the 40th ACM SIGPLAN Conference on Programming Language Design and Implementation},
  series    = {PLDI '19},
  year      = {2019},
  doi       = {10.1145/3314221.3314596}
}

@article{gupta2020counter,
  author  = {Gupta, Shubhani and Rose, Abhishek and Bansal, Sorav},
  title   = {Counterexample-guided correlation algorithm for translation validation},
  journal = {Proc. ACM Program. Lang.},
  volume  = {4},
  number  = {OOPSLA},
  year    = {2020},
  doi     = {10.1145/3428289}
}

@inproceedings{barthe2011product,
  author    = {Barthe, Gilles and Crespo, Juan Manuel and Kunz, C{\'e}sar},
  title     = {Relational verification using product programs},
  booktitle = {Proceedings of the 17th International Conference on Formal Methods},
  series    = {FM '11},
  year      = {2011}
}

@inproceedings{kundu2009parameterized,
  author    = {Kundu, Sudipta and Tatlock, Zachary and Lerner, Sorin},
  title     = {Proving optimizations correct using parameterized program equivalence},
  booktitle = {Proceedings of the 30th ACM SIGPLAN Conference on Programming Language Design and Implementation},
  series    = {PLDI '09},
  year      = {2009},
  doi       = {10.1145/1542476.1542513}
}

@article{leroy2009compcert,
  author  = {Leroy, Xavier},
  title   = {Formal verification of a realistic compiler},
  journal = {Commun. ACM},
  year    = {2009},
  doi     = {10.1145/1538788.1538814}
}

@inproceedings{zhao2012vellvm,
  author    = {Zhao, Jianzhou and Nagarakatte, Santosh and Martin, Milo M.K. and Zdancewic, Steve},
  title     = {Formalizing the {LLVM} intermediate representation for verified program transformations},
  booktitle = {Proceedings of the 39th Annual ACM SIGPLAN-SIGACT Symposium on Principles of Programming Languages},
  series    = {POPL '12},
  year      = {2012},
  doi       = {10.1145/2103656.2103709}
}

@inproceedings{mullen2016peek,
  author    = {Mullen, Eric and Zuniga, Daryl and Tatlock, Zachary and Grossman, Dan},
  title     = {Verified peephole optimizations for {CompCert}},
  booktitle = {Proceedings of the 37th ACM SIGPLAN Conference on Programming Language Design and Implementation},
  series    = {PLDI '16},
  year      = {2016},
  doi       = {10.1145/2908080.2908109}
}

@book{gordon1979edinburgh,
  author    = {Gordon, Michael J. C. and Milner, Robin and Wadsworth, Christopher P.},
  title     = {{Edinburgh LCF}: A mechanised logic of computation},
  series    = {LNCS},
  publisher = {Springer},
  year      = {1979},
  doi       = {10.1007/3-540-09724-4}
}

@inproceedings{moura2021lean4,
  author    = {Moura, Leonardo de and Ullrich, Sebastian},
  title     = {The {Lean} 4 theorem prover and programming language},
  booktitle = {Proceedings of the 28th International Conference on Automated Deduction},
  series    = {CADE '21},
  year      = {2021},
  doi       = {10.1007/978-3-030-79876-5_37}
}

@inproceedings{moura2008z3,
  author    = {Moura, Leonardo de and Bj{\o}rner, Nikolaj},
  title     = {{Z3}: An efficient {SMT} solver},
  booktitle = {Proceedings of the Theory and Practice of Software, 14th International Conference on Tools and Algorithms for the Construction and Analysis of Systems},
  series    = {TACAS '08},
  year      = {2008}
}

@inproceedings{flanagan2001houdini,
  author    = {Flanagan, Cormac and Leino, K. Rustan M.},
  title     = {Houdini, an annotation assistant for {ESC/Java}},
  booktitle = {Proceedings of the International Symposium of Formal Methods Europe on Formal Methods for Increasing Software Productivity},
  series    = {FME '01},
  year      = {2001}
}

@misc{veir,
  author       = {{OpenCompl}},
  title        = {{VeIR}: Verified intermediate representation},
  howpublished = {\url{https://github.com/opencompl/veir}},
  note         = {Accessed October 2026}
}

@inproceedings{bhat2024peephole,
  author    = {Bhat, Siddharth and Keizer, Alex and Hughes, Chris and Goens, Andr{\'e}s and Grosser, Tobias},
  title     = {Verifying peephole rewriting in {SSA} compiler {IRs}},
  booktitle = {Interactive Theorem Proving},
  series    = {ITP '24},
  year      = {2024},
  doi       = {10.4230/LIPIcs.ITP.2024.9}
}

@inproceedings{sewell2013seL4tv,
  author    = {Sewell, Thomas Arthur Leck and Myreen, Magnus O. and Klein, Gerwin},
  title     = {Translation validation for a verified {OS} kernel},
  booktitle = {Programming Language Design and Implementation},
  series    = {PLDI '13},
  year      = {2013},
  doi       = {10.1145/2491956.2462183}
}

@inproceedings{kasampalis2021keq,
  author    = {Kasampalis, Theodoros and Park, Daejun and Lin, Zhengyao and Adve, Vikram S. and Ro{\c{s}}u, Grigore},
  title     = {Language-parametric compiler validation with application to {LLVM}},
  booktitle = {Architectural Support for Programming Languages and Operating Systems},
  series    = {ASPLOS '21},
  year      = {2021}
}

@article{mikek2026destiva,
  author  = {Mikek, Benjamin and Bommineni, Chathur and Zhang, Qirun and Reps, Thomas},
  title   = {Spatial and temporal decomposition for faster translation validation},
  journal = {Proc. ACM Program. Lang.},
  volume  = {10},
  number  = {OOPSLA2},
  year    = {2026},
  doi     = {10.1145/3839512}
}

@misc{llvmoptbench,
  author       = {Zheng, Yingwei},
  title        = {{llvm-opt-benchmark-nightly}: An {LLVM} {IR} dataset for data-driven compiler optimization research},
  howpublished = {\url{https://github.com/dtcxzyw/llvm-opt-benchmark-nightly}},
  note         = {Accessed October 2026}
}

@article{berger2025armtv,
  author  = {Berger, Ryan and Briles, Mitch and Boushehrinejad Moradi, Nader and Coughlin, Nicholas and Lam, Kait and Lopes, Nuno P. and Mada, Stefan and Tirpankar, Tanmay and Regehr, John},
  title   = {Translation validation for {LLVM}'s {AArch64} backend},
  journal = {Proc. ACM Program. Lang.},
  volume  = {9},
  number  = {OOPSLA2},
  year    = {2025},
  doi     = {10.1145/3763147}
}

@inproceedings{bang2022mlirtv,
  author    = {Bang, Seongwon and Nam, Seunghyeon and Chun, Inwhan and Jhoo, Ho Young and Lee, Juneyoung},
  title     = {{SMT}-based translation validation for machine learning compiler},
  booktitle = {Computer Aided Verification},
  series    = {CAV '22},
  year      = {2022}
}

@misc{liao2026trivet,
  author       = {Liao, Chunhao and Xu, Hongxu and Zhou, Xintong and Zhang, Yizhou and Sun, Chengnian},
  title        = {{LLVM} translation validation automated with large language models and {Lean}},
  howpublished = {arXiv:2609.19583},
  year         = {2026}
}

@inproceedings{dasgupta2020lifters,
  author    = {Dasgupta, Sandeep and Dinesh, Sushant and Venkatesh, Deepan and Adve, Vikram S. and Fletcher, Christopher W.},
  title     = {Scalable validation of binary lifters},
  booktitle = {Programming Language Design and Implementation},
  series    = {PLDI '20},
  year      = {2020}
}

@inproceedings{jelvani2026locally,
  author    = {Jelvani, Alborz and Martin, Richard P. and Nagarakatte, Santosh},
  title     = {Exploring locally bounded translation validation},
  booktitle = {State Of the Art in Program Analysis},
  series    = {SOAP '26},
  year      = {2026},
  doi       = {10.1145/3814987.3814994}
}

@inproceedings{yin2025hec,
  author    = {Yin, Jiaqi and Song, Zhan and Bohm Agostini, Nicolas and Tumeo, Antonino and Yu, Cunxi},
  title     = {{HEC}: Equivalence verification checking for code transformation via equality saturation},
  booktitle = {USENIX Annual Technical Conference},
  series    = {ATC '25},
  year      = {2025}
}

@article{dubey2026volta,
  author  = {Driscoll, Benjamin and Dubey, Kshitij and Wei, Anjiang and Kayal, Neeraj and Sharma, Rahul and Aiken, Alex},
  title   = {Equivalence checking of {ML} {GPU} kernels},
  journal = {Proc. ACM Program. Lang.},
  volume  = {10},
  number  = {OOPSLA2},
  year    = {2026},
  doi     = {10.1145/3839470}
}

@inproceedings{taneja2025llmvectorizer,
  author    = {Taneja, Jubi and Laird, Avery and Yan, Cong and Musuvathi, Madan and Lahiri, Shuvendu K.},
  title     = {{LLM-Vectorizer}: {LLM}-based verified loop vectorizer},
  booktitle = {Code Generation and Optimization},
  series    = {CGO '25},
  year      = {2025}
}

@article{wang2025enhancing,
  author  = {Wang, Yanzhao and Xie, Fei},
  title   = {Enhancing translation validation of compiler transformations with large language models},
  journal = {International Journal of Software Engineering and Knowledge Engineering},
  year    = {2025}
}

@inproceedings{cummins2024llmcompiler,
  author    = {Cummins, Chris and Seeker, Volker and Grubisic, Dejan and Rozi{\`e}re, Baptiste and Gehring, Jonas and Synnaeve, Gabriel and Leather, Hugh},
  title     = {{LLM} compiler: Foundation language models for compiler optimization},
  booktitle = {Proceedings of the 34th ACM SIGPLAN International Conference on Compiler Construction},
  series    = {CC '25},
  year      = {2025},
  doi       = {10.1145/3708493.3712691}
}

@inproceedings{fang2026veriopt,
  author    = {Fang, Xiangxin and Kang, Jiaqin and Rocha, Rodrigo and Ainsworth, Sam and Mukhanov, Lev},
  title     = {{LLM-VeriOpt}: Verification-guided reinforcement learning for {LLM}-based compiler optimization},
  booktitle = {Proceedings of the IEEE/ACM International Symposium on Code Generation and Optimization},
  series    = {CGO '26},
  year      = {2026}
}

@inproceedings{lee2021memory,
  author    = {Lee, Juneyoung and Kim, Dongjoo and Hur, Chung-Kil and Lopes, Nuno P.},
  title     = {An {SMT} encoding of {LLVM}'s memory model for bounded translation validation},
  booktitle = {Computer Aided Verification},
  series    = {CAV '21},
  year      = {2021}
}

@inproceedings{feng2005cutpoints,
  author    = {Feng, Xiushan and Hu, Alan J.},
  title     = {Cutpoints for formal equivalence verification of embedded software},
  booktitle = {Proceedings of the 5th ACM International Conference on Embedded Software},
  series    = {EMSOFT '05},
  year      = {2005}
}

@inproceedings{jubi2020testing,
  author    = {Taneja, Jubi and Liu, Zhengyang and Regehr, John},
  title     = {Testing static analyses for precision and soundness},
  booktitle = {Proceedings of the 18th ACM/IEEE International Symposium on Code Generation and Optimization},
  series    = {CGO '20},
  year      = {2020}
}

@article{wang2025javart,
  author  = {Wang, Hanzhang and Peng, Wei and Wang, Wenwen and Lu, Yunping and Yew, Pen-Chung and Zhang, Weihua},
  title   = {{JavART}: A lightweight rule-based {JIT} compiler using translation rules extracted from a learning approach},
  journal = {Proc. ACM Program. Lang.},
  volume  = {9},
  number  = {OOPSLA1},
  year    = {2025}
}

@misc{costa2026aicompilercompilingtriton,
  author        = {Costa, Fran{\c{c}}ois and Castes, Charly and Bourgeat, Thomas and Mirhoseini, Azalia},
  title         = {{AI} as a compiler: Compiling {Triton} kernels without the {Triton} compiler},
  howpublished  = {arXiv:2609.36800},
  year          = {2026},
  url           = {https://arxiv.org/abs/2609.36800},
  eprint        = {2609.36800},
  archiveprefix = {arXiv},
  primaryclass  = {cs.AI}
}

@article{lobo2026towardsremoving,
  author     = {Lobo, Pedro and McIver, John and Mitenkov, George and Lee, Juneyoung and Sundararajah, Kirshanthan and Lopes, Nuno P.},
  title      = {Towards removing undef values from {LLVM} {IR}},
  journal    = {Proc. ACM Program. Lang.},
  volume     = {10},
  number     = {PLDI},
  year       = {2026},
  doi        = {10.1145/3808250},
}

@inproceedings{li2023spoq,
  author    = {Li, Xupeng and Li, Xuheng and Qiang, Wei and Gu, Ronghui and Nieh, Jason},
  title     = {{Spoq}: Scaling machine-checkable systems verification in {Coq}},
  booktitle = {17th USENIX Symposium on Operating Systems Design and Implementation},
  series    = {OSDI '23},
  year      = {2023},
  url       = {https://www.usenix.org/conference/osdi23/presentation/li-xupeng}
}

@misc{linusemailo2o3,
  author       = {Torvalds, Linus},
  title        = {Re: [{PATCH} 0/2] {Kconfig}: {-O3} enablement},
  howpublished = {\url{https://lists.openwall.net/linux-kernel/2022/06/24/1086}},
  year         = {2022},
  note         = {Accessed October 2026}
}

\ifbool{ShowAppendix}{%
\clearpage
\nobalance
\appendix
\section{Benchmark Evaluation (More Details)}
\label{app:eval-benchmark}

\smalltitle{Revision}
Our experiment uses
LLVM at tag \code{llvmorg-22.1.0},
\alive at commit \code{0dc2be5f}, and
VeIR at commit \code{a7cff357}.
\destiva is from its Zenodo artifact in record \code {21729948}, built with its patched LLVM at commit \code{027447c6} and Z3 4.12.3.

\begin{figure}[tb]
  \centering
  \includegraphics[width=\linewidth]{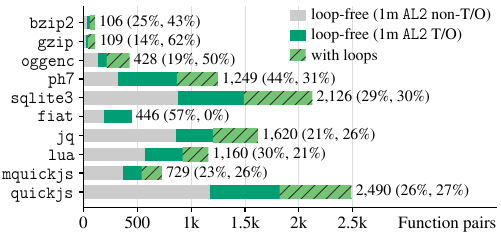}
  \caption{
    Total function pairs per benchmark project, split into
    (1) loop-free pairs on which \alive does not time out within one minute,
    (2) loop-free pairs on which \alive does time out within one minute, and
    (3) pairs with loops.
    Labels to the right of each bar give the total pairs and the percentages of loop-free timeouts and pairs with loops.
  }
  \label{fig:benchmark-breakdown}
\end{figure}

\smalltitle{Benchmark}
The six \destiva projects come from the same Zenodo record, with the remaining four from \texttt{llvm-opt-benchmark} hosted on Hugging Face.
For each function, we obtain the unoptimized version from the corresponding source and optimize it using \destiva's LLVM build.
\Cref{fig:benchmark-breakdown} shows the number of function pairs contributed by each project.

\smalltitle{Failure analysis}
We categorize all pairs for which \alivepp returns \emph{unknown}, then examine pairs verified only by a baseline to distinguish search limitations from limitations of \itvframework.

\smallsmalltitle{Why \alivepp returns unknown}
Besides \SimpleVerified{} verified and \SimpleRefuted{} refuted pairs, the remaining return unknown for four reasons:
\begin{itemize}
    \item \emph{Time exhausted}:
    \SimpleOutOfTime{} runs (\SimpleOutOfTimePct\%: \SimpleHardOutOfTime{} loop-free and \SimpleLoopOutOfTime{} with loops) reach the 600\,s time limit.
    \item \emph{Search exhausted}:
    \SimpleOutOfSearch{} runs (\SimpleOutOfSearchPct\%: \SimpleHardOutOfSearch{} loop-free and \SimpleLoopOutOfSearch{} with loops) exhaust \alivepp's default search limits on cuts and loop unfoldings, before reaching the time limit.
    \item \emph{Unsupported features}:
    \SimpleOutOfSupport{} runs (\SimpleOutOfSupportPct\%: \SimpleHardOutOfSupport{} loop-free and \SimpleLoopOutOfSupport{} with loops) encounter features not currently supported by \itvframework or \alivepp, such as indirect calls (\Cref{ssec:assumptions}).
    \item \emph{Outside the model}:
    The remaining \SimpleOutOfScope{} pairs (\SimpleOutOfScopePct\%: \SimpleHardOutOfScope{} loop-free and \SimpleLoopOutOfScope{} with loops) contain \lstcode{undef}, which is outside our assumed no-\lstcode{undef} model (\Cref{ssec:assumptions}).
\end{itemize}

Because most unknown runs exhaust time or search budgets, we investigate whether increasing these budgets improves \alivepp's verification coverage in \Cref{ssec:rq3}.

\smallsmalltitle{Why \alivepp misses pairs verified by a baseline}
\alivepp fails to verify \LostCases{} loop-free pairs verified by \alive or \destiva.
Of these, \LostSupport{} reflect implementation limitations in \itvframework's IR support, and \LostRefuted{} stems from one of the two bugs of \alive mentioned previously.
The remaining \LostSearched{} pairs (\LostSearchedPct\%: \LostOutOfTime{} time and \LostOutOfSearch{} search exhausted) point to search heuristics and budgets rather than fundamental limitations of \itvframework.
The most common cause (\CauseA{} of \LostSearched{} pairs) is that \alive refutes local refinement checks for rewrites (\Cref{ssec:tactics-rewrite});
rechecking these rewrites at the whole-function level succeeds in \WholeVerified{} of \WholeChecked{} checks.
Other cases find no usable cut point (\CauseB{} pairs), repeatedly backtrack from ineffective cuts (\CauseC{} pairs), spend their budget on preconditions while leaving provable callee goals unchecked (\CauseD{} pairs), or leave goals requiring more than the 60\,s per-query limit (\CauseE{} pairs).
These findings suggest potential implementation improvements in the future:
broader context for rewrite checks, better cut selection, and fairer goal scheduling.
By separating search from trusted checking, \itvframework allows these improvements in \alivepp or its own engine without enlarging the trusted base.

\begin{table}[tb]
  \centering
  \footnotesize
  \caption{%
    Rewriting tactics dominate proof search, while decomposition unlocks the hardest proofs.
    ``Total'' counts successful tactic applications.
    ``\# Proofs'' and ``\% Proofs'' give the number and percentage of proofs using each tactic.
    ``Max. / Proof'' gives the maximum number of applications of each tactic in a single certificate.
  }
  \label{tab:rq1-tactics}
  \begin{tabular}{lrrrr}
  \toprule
  \bf Tactic & \bf Total & \bf \# Proofs & \bf \% Proofs & \bf Max / Proof \\
  \midrule
  \multicolumn{5}{l}{\emph{Decomposition}} \\
\quad Induction & 374 & 99 & 9.3 & 12 \\
\quad Cuts & 563 & 240 & 22.7 & 13 \\
\quad Cases & 4 & 3 & 0.3 & 2 \\
\multicolumn{5}{l}{\emph{Rewrite}} \\
\quad Rewrites & 23 & 20 & 1.9 & 2 \\
\quad Transactions & 6{,}239 & 1{,}040 & 98.2 & 106 \\
\quad Interposition & 3{,}140 & 990 & 93.5 & 25 \\
\quad Unfoldings & 19 & 19 & 1.8 & 1 \\
\multicolumn{5}{l}{\emph{Check}} \\
\quad By \alive{} & 2{,}974 & 1{,}059 & 100.0 & 15 \\
\quad By \seqcheck{} & 2{,}166 & 871 & 82.2 & 23 \\
 
  \bottomrule
  \end{tabular}
\end{table}

\smalltitle{Tactic analysis}
\Cref{tab:rq1-tactics} summarizes the application details of each tactic category during \alivepp's proof search in the benchmark evaluation.

\begin{figure}[tb]
  \centering
  \includegraphics[width=\columnwidth]{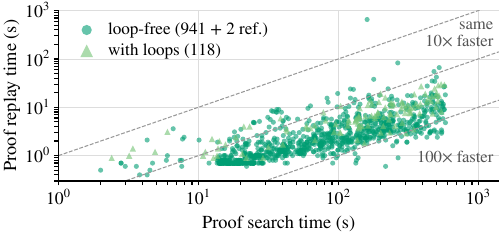}
  \caption{%
    The kernel accepts all \ReplayAccepted{} certificates in a median of \ReplayPercent\% of search time.
    Each point compares kernel replay time on the replay machine against proof search time.
  }
  \label{fig:rq1-kernel-replay}
\end{figure}

\smalltitle{Proof replay}
\Cref{fig:rq1-kernel-replay} shows the distributions of proof search and replay times.
\alivepp searches for proofs on the evaluation machine, while the \itvframework kernel replays each proof on the lower-performance replay machine.
To validate the kernel's soundness checks, we generated \TamperForgeries{} well-formed forged certificates in four ways (such as recording a step on the wrong side or dropping a precondition's call-site proof); the kernel rejects all \TamperRejected{}.

\smalltitle{Checking each pass separately}
Like \alivepp and \destiva, \alive also supports pass-by-pass verification.
Specifically, this mode of \alive validates each pair of function versions before and after a pass in the \lstcode{-O3} optimization pipeline.
\destiva uses heuristics to group passes and extract local changes for refinement check, treating LLVM analysis results as trusted facts.
In contrast, \alivepp (1) supports finer-grained edits and rewrites within or beyond the optimization pipeline, (2) relies on \itvframework to verify each analysis fact rather than trusting it, and (3) supports fact refinement, reversion, and backtracking when verification fails.
Therefore, we also run this mode on loop-free pairs as part of the benchmark evaluation.

Consequently, \alivepp achieves \SimpleOverPbpFactor$\times$ the verified cases of this mode while consuming fewer CPU hours:
this mode verifies \PbpVerified{} (\PbpPct\%) in \PbpHours{} CPU hours of computation,
against \SimpleHardVerified{} for \alivepp in \PbpSimpleHours{} hours.
For verified cases, this mode is \RatioPbp$\times$ faster than \alivepp, as is \destiva, because \alivepp spends additional time on fact verification and backtracking-based search.
\alivepp fails to verify \PbpOnly{} cases that this mode verifies:
it runs out of time on \PbpOnlyOutOfTime{}, exhausts search on \PbpOnlyOutOfSearch{}, and encounters unsupported constructs on \PbpOnlyOutOfSupport{};
\PbpOnlyLost{} of them are among the \LostCases{} pairs that \Cref{ssec:rq1} examines.

\begin{figure}[tb]
    \centering
    \includegraphics[width=\linewidth]{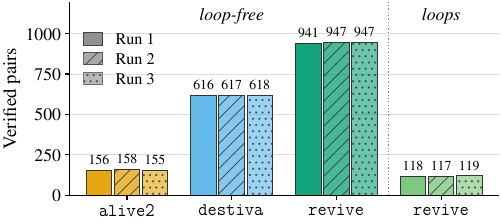}
    \caption{
      Statistics of the three experiment runs.
      Differences among the three runs are negligible.
    }
    \label{fig:rerun-main}
\end{figure}

\begin{figure*}[tb]
    \centering
    \begin{subfigure}[b]{0.45\textwidth}
      \includegraphics[width=\linewidth]{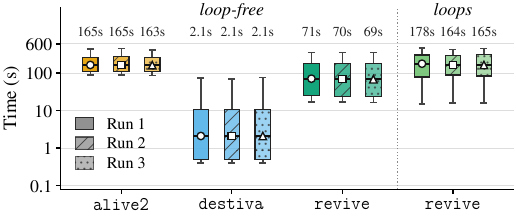}
      \caption{Verification time distributions.}
    \end{subfigure}\hfill
    \begin{subfigure}[b]{0.45\textwidth}
      \includegraphics[width=\linewidth]{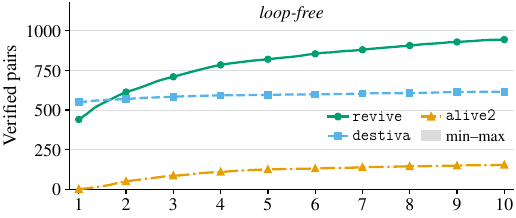}
      \caption{Verified pairs over time.}
    \end{subfigure}
    \caption{
      Statistics of the three experiment runs.
      Differences among the three runs are negligible.
    }
    \label{fig:rerun-timing}
\end{figure*}

\smalltitle{Repeated experiments}
We rerun the experiments two additional times with the same configuration as RQ1 (\Cref{ssec:rq1}) to eliminate possible load-related variance.
\Cref{fig:rerun-main} and \Cref{fig:rerun-timing} display the results.

\section{Linux \& QEMU Verification (More Details)}
\label{app:eval-system}

\begin{table}[tb]
    \centering
    \scriptsize
    \setlength{\tabcolsep}{.45em}
    \caption{
        Breakdown of functions verified by \alivepp across Linux subsystems.
        ``T.'', ``S.'', and ``V.'' denote total, in-scope, and verified functions, respectively.
    }
    \label{tab:rq5-linux-subsystems}
    \begin{tabular}{lrrrrrrrrr}
    \toprule
    &
    & \multicolumn{3}{c}{\bf Loop-Free}
    & \multicolumn{2}{c}{\bf With Loops}
    & \multicolumn{3}{c}{\bf Verified} \\
    \cmidrule(lr){3-5}\cmidrule(lr){6-7}\cmidrule(l){8-10}
    \bf Subsys.
    & \bf Total
    & T. & S. & V.
    & T. & V.
    & \# & \%S. & \%T. \\
    \midrule
    \code{net} & 40{,}930 & 37{,}982 & 11{,}895 & 11{,}294 & 2{,}948 & 0 & 11{,}294 & 76.1 & 27.6 \\
\code{driv/gpu} & 31{,}139 & 28{,}465 & 9{,}722 & 9{,}184 & 2{,}674 & 0 & 9{,}184 & 74.1 & 29.5 \\
\code{fs} & 25{,}447 & 23{,}618 & 6{,}645 & 6{,}414 & 1{,}829 & 0 & 6{,}414 & 75.7 & 25.2 \\
\code{kernel} & 21{,}213 & 19{,}516 & 6{,}170 & 5{,}931 & 1{,}697 & 0 & 5{,}931 & 75.4 & 28.0 \\
\code{mm} & 13{,}938 & 12{,}895 & 3{,}815 & 3{,}703 & 1{,}043 & 0 & 3{,}703 & 76.2 & 26.6 \\
\code{arch} & 9{,}976 & 9{,}226 & 3{,}141 & 3{,}030 & 750 & 10 & 3{,}040 & 78.1 & 30.5 \\
\code{driv/net} & 5{,}446 & 4{,}869 & 1{,}547 & 1{,}448 & 577 & 0 & 1{,}448 & 68.2 & 26.6 \\
\code{lib} & 4{,}253 & 3{,}570 & 1{,}192 & 1{,}104 & 683 & 1 & 1{,}105 & 58.9 & 26.0 \\
\code{block} & 4{,}128 & 3{,}789 & 1{,}276 & 1{,}204 & 339 & 0 & 1{,}204 & 74.6 & 29.2 \\
\code{driv/usb} & 3{,}773 & 3{,}296 & 1{,}147 & 1{,}100 & 477 & 0 & 1{,}100 & 67.7 & 29.2 \\
\code{driv/acpi} & 3{,}474 & 3{,}028 & 1{,}135 & 1{,}044 & 446 & 0 & 1{,}044 & 66.0 & 30.1 \\
\code{io\_uring} & 3{,}318 & 3{,}147 & 888 & 823 & 171 & 0 & 823 & 77.7 & 24.8 \\
\code{driv/tty} & 3{,}072 & 2{,}870 & 1{,}014 & 958 & 202 & 0 & 958 & 78.8 & 31.2 \\
\code{sound} & 2{,}877 & 2{,}558 & 893 & 824 & 319 & 0 & 824 & 68.0 & 28.6 \\
\code{crypto} & 2{,}624 & 2{,}522 & 1{,}103 & 985 & 102 & 0 & 985 & 81.7 & 37.5 \\
 
    \bottomrule
    \end{tabular}
\end{table}

\begin{table}[tb]
    \centering
    \scriptsize
    \setlength{\tabcolsep}{.425em}
    \caption{
        Breakdown of functions verified by \alivepp across QEMU subsystems.
        ``T.'', ``S.'', and ``V.'' denote total, in-scope, and verified functions, respectively.
    }
    \label{tab:rq5-qemu-subsystems}
    \begin{tabular}{lrrrrrrrrr}
    \toprule
    &
    & \multicolumn{3}{c}{\bf Loop-Free}
    & \multicolumn{2}{c}{\bf With Loops}
    & \multicolumn{3}{c}{\bf Verified} \\
    \cmidrule(lr){3-5}\cmidrule(lr){6-7}\cmidrule(l){8-10}
    \bf Subsys.
    & \bf Total
    & T. & S. & V.
    & T. & V.
    & \# & \%S. & \%T. \\
    \midrule
    \code{tgt/arm} & 14{,}760 & 12{,}186 & 11{,}362 & 10{,}584 & 2{,}574 & 244 & 10{,}828 & 77.7 & 73.4 \\
\code{tests} & 6{,}019 & 5{,}252 & 2{,}967 & 2{,}781 & 767 & 40 & 2{,}821 & 75.5 & 46.9 \\
\code{tgt/i386} & 4{,}022 & 3{,}286 & 2{,}668 & 2{,}352 & 736 & 90 & 2{,}442 & 71.7 & 60.7 \\
\code{qapi} & 3{,}424 & 3{,}300 & 2{,}280 & 1{,}716 & 124 & 0 & 1{,}716 & 71.4 & 50.1 \\
\code{hw/net} & 3{,}271 & 3{,}034 & 2{,}551 & 2{,}348 & 237 & 12 & 2{,}360 & 84.6 & 72.1 \\
\code{block} & 3{,}155 & 2{,}678 & 1{,}871 & 1{,}644 & 477 & 17 & 1{,}661 & 70.7 & 52.6 \\
\code{tgt/riscv} & 2{,}713 & 2{,}078 & 1{,}919 & 1{,}797 & 635 & 3 & 1{,}800 & 70.5 & 66.3 \\
\code{hw/misc} & 2{,}550 & 2{,}403 & 2{,}113 & 2{,}006 & 147 & 19 & 2{,}025 & 89.6 & 79.4 \\
\code{hw/virtio} & 2{,}300 & 2{,}133 & 1{,}725 & 1{,}596 & 167 & 14 & 1{,}610 & 85.1 & 70.0 \\
\code{hw/arm} & 2{,}264 & 2{,}043 & 1{,}765 & 1{,}669 & 221 & 10 & 1{,}679 & 84.5 & 74.2 \\
\code{ui} & 2{,}240 & 1{,}969 & 1{,}296 & 1{,}148 & 271 & 5 & 1{,}153 & 73.6 & 51.5 \\
\code{accel} & 2{,}008 & 1{,}580 & 1{,}075 & 1{,}034 & 428 & 19 & 1{,}053 & 70.1 & 52.4 \\
\code{hw/i386} & 1{,}896 & 1{,}746 & 1{,}394 & 1{,}292 & 150 & 2 & 1{,}294 & 83.8 & 68.2 \\
\code{hw/display} & 1{,}673 & 1{,}061 & 868 & 800 & 612 & 59 & 859 & 58.0 & 51.3 \\
\code{util} & 1{,}567 & 1{,}262 & 802 & 729 & 305 & 15 & 744 & 67.2 & 47.5 \\
 
    \bottomrule
    \end{tabular}
\end{table}

\smalltitle{Subsystem coverage}
\Cref{tab:rq5-linux-subsystems} and \Cref{tab:rq5-qemu-subsystems} present the number and percentage of verified cases of each subsystem in Linux and QEMU, respectively, ranked by the total number of functions each subsystem contains.

\smalltitle{Certificate replay}
On the replay machine, the standalone kernel accepts all but \AppsReplayUnfinished{} certificates, with a median replay time of \LinuxReplayMedianTime\,s for Linux and \QemuReplayMedianTime\,s for QEMU.
The remaining \AppsReplayUnfinished{} are proofs in which no obligation fails:
some \alive queries that the search answered within its 60\,s limit exceed the kernel's ten-minute timeout.
This points to a direct implementation improvement for the kernel:
rather than invoking \alive to re-solve each query at replay time,
the certificate could record the solver's \code{UNSAT} proofs so the kernel can check them directly and avoid SMT solving during replay.

\section{Case Study}
\label{app:case-study}

We first describe the two refutations of \alivepp (\Cref{ssec:rq1}), which are false alarms caused by bugs in \alive.
We then present several interesting cases verified by \alivepp.

\smalltitle{Bug \#1: \code{initializes}}
The first bug occurs in \lstcode{fiat\_25519\_relax}, due to \alive's overly strict interpretation of \lstcode{initializes}.
This case can be reduced to the following pair, with the unoptimized code on the left:
\vspace{-1.5em}
\begin{figure}[H]
    \renewcommand{\codefontsize}{\scriptsize}
    \begin{minipage}[t]{.4\columnwidth}
\highlightmultilines{-2,-4}
\begin{lstlisting}
define void @f(
  ptr %out,
  ptr %in
) {
  %v = load i8, ptr %in
  store i8 %v, ptr %out
  ret void
}
\end{lstlisting}
    \end{minipage}\hfill
    \begin{minipage}[t]{.585\columnwidth}
\highlightmultilines{+2,+4}
\begin{lstlisting}[numberstyle={\let\thelstnumber\empty}]
define void @f(
  ptr initializes((0, 1)) %out,
  ptr %in
) memory(argmem: readwrite) {
  %v = load i8, ptr %in
  store i8 %v, ptr %out
  ret void
}
\end{lstlisting}
    \end{minipage}
\end{figure}
\vspace{-1.5em}

The attribute \lstcode{initializes((0, 1)) \%out} asserts that,
the function \lstcode{@f} must write \lstcode{\%out}'s the first byte before returning (Line~7) and does not read the byte before the write (Line~6).
\alive rejects the optimized function when \lstcode{\%out} aliases \lstcode{\%in},
because \alive treats the load (Line~5) as a read before initialization, which is UB in the target but not in the source.
However, this is a false alarm
because the LangRef states that
``This attribute only holds for the memory accessed via \emph{this} pointer parameter.
Other arbitrary accesses to the same memory via \emph{other} pointers are allowed.''
This means, loads through \lstcode{\%in} (which is \emph{an other pointer}) are allowed.
Note that adding \lstcode{initializes((0, 1))} to the unoptimized version eliminates this false alarm, because the source then exhibits undefined behavior under \alive's semantics.

\smalltitle{Bug \#2: external calls}
The second bug occurs in \lstcode{ph7\_context\_pop\_aux\_data},
because \alive allows an external call to return a pointer to a stack slot that has \emph{not} escaped.
This case can be reduced to the following:
\vspace{-1.5em}
\begin{figure}[H]
    \renewcommand{\codefontsize}{\scriptsize}
    \begin{minipage}[t]{.495\columnwidth}
\highlightmultilines{-10,-14,-15,-16,-17,-18}
\begin{lstlisting}
declare ptr @ext(
  ptr noundef
) willreturn

define ptr @f(
  ptr noundef

  %ctx
) {
  %s = alloca ptr
  %u = load ptr, ptr %ctx
  %t = getelementptr inbounds
    nuw i8, ptr %u, i64 40
  %p = call ptr @ext(
    ptr noundef %t)
  store ptr %p, ptr %s
  %q = load ptr, ptr %s
  %v = load ptr, ptr %q
  ret ptr %v
}
\end{lstlisting}
    \end{minipage}\hfill
    \begin{minipage}[t]{.495\columnwidth}
\highlightmultilines{+7,+14,+15,+18}
\begin{lstlisting}[numberstyle={\let\thelstnumber\empty}]
declare ptr @ext(
  ptr noundef
) willreturn

define ptr @f(
  ptr noundef
  readonly captures(none)
  %ctx
) {

  %u = load ptr, ptr %ctx
  %t = getelementptr inbounds 
    nuw i8, ptr %u, i64 40
  %p = tail call ptr @ext(
    ptr noundef nonnull %t)

  
  %v = load ptr, ptr %p
  ret ptr %v
}
\end{lstlisting}
    \end{minipage}
\end{figure}
\vspace{-1.5em}

The optimization removes the stack slot \lstcode{\%s} (Line~10) and forwards the result of the external call \lstcode{@ext} (Lines~14--15) directly to the final load (Line~18), instead of going through the store and reload (Line~10, Lines~16--17).
\alive rejects the optimized function
because in its counterexample the call returns a pointer to \lstcode{\%s}:
the source then stores this pointer into \lstcode{\%s}, reloads it, and loads through it (Line~18), which is well defined,
whereas the target has no slot for \lstcode{\%s}, so the same load goes through an invalid pointer and is UB.
However, this is a false alarm
because the address of \lstcode{\%s} is never passed to \lstcode{@ext} or stored anywhere before the call (Line~14),
so any pointer returned by \lstcode{@ext} is \emph{not} based on \lstcode{\%s},
and accessing \lstcode{\%s} through it is UB in the source as well.
This \alive bug was fixed shortly before the submission of this paper.

\smalltitle{A deep decomposition of \code{fiat}}
\lstcode{@fiat\_p448\_carry} propagates carries through a 448-bit number stored in eight 64-bit words.
Its unoptimized source has \FiatSourceSize{} instructions, and its target has \FiatTargetSize{}.
\alive and \destiva both time out on the pair after ten minutes.
\alivepp proves it in \FiatSeconds\,s with \FiatCuts{} cuts and \FiatStrengthened{} verified preconditions,
and the kernel replays the certificate with \FiatReplayQueries{} solver queries in \FiatReplaySeconds\,s.

\smalltitle{A vectorized loop from QEMU}
This case is \lstcode{@is\_supported\_silicon\_rev} (simplified for brevity).
The unoptimized version contains a loop, \ie, \lstcode{loop.header}, \lstcode{loop.body}, and \lstcode{loop.latch}, that scans an 8-element global table (Line~1) for a matching revision ID (Lines~17--20) and exits early on a match (Line~21).
\lstcode{-O3} completely unrolls the loop,
converts the early-exit branches into branchless \lstcode{select}s,
and SLP-vectorizes it.
The optimized version then operates over \lstcode{<8 x i32>} vectors (Lines~38--43).
\alivepp proves the pair end to end without relying on compiler analyses.
It first peels the source loop using \seqcheck and removes the unreachable residual loop from the source alone, with the corresponding proof obligation discharged by \alive.
It then interposes \QemuVecInterposes{} intermediate programs produced by \lstcode{-O3} and combines a decomposition cut, a pre-proved VeIR rewrite, and \QemuVecWindows{} transactions to flatten the peeled scalar iterations and establish the \lstcode{<8 x i32>} vectorization step.
The search takes \QemuVecSeconds\,s, and the standalone kernel replays the certificate in \QemuVecReplaySeconds\,s (\QemuVecReplayQueries{} solver queries).
{
\renewcommand{\codefontsize}{\scriptsize}
\begin{lstlisting}
@aspeed_silicon_revs = external hidden global [8 x i32], align 16

; unoptimized version
define zeroext i1 @is_supported_silicon_rev(i32 noundef %rev) {
entry:
  %i = alloca i32, align 4
  store i32 0, ptr %i, align 4
  br label %loop.header

loop.header:
  %iv = load i32, ptr %i, align 4
  %idx = sext i32 %iv to i64
  %lt = icmp ult i64 %idx, 8
  br i1 %lt, label %loop.body, label %miss

loop.body:
  %gep = getelementptr inbounds [8 x i32], 
    ptr @aspeed_silicon_revs, i64 0, i64 %idx
  %val = load i32, ptr %gep, align 4
  %eq = icmp eq i32 %rev, %val
  br i1 %eq, label %hit, label %loop.latch

loop.latch:
  %inc = add i32 %iv, 1
  store i32 %inc, ptr %i, align 4
  br label %loop.header

miss:
  ret i1 false

hit:
  ret i1 true
}

; optimized version
define zeroext i1 @is_supported_silicon_rev(i32 noundef %rev) {
entry:
  %v = load <8 x i32>, ptr @aspeed_silicon_revs, align 16
  %ins = insertelement <8 x i32> poison, i32 %rev, i64 0
  %spl = shufflevector <8 x i32> %ins,
    <8 x i32> poison, <8 x i32> zeroinitializer
  %frz = freeze <8 x i32> %v
  %cmp = icmp eq <8 x i32> %spl, %frz
  %msk = bitcast <8 x i1> %cmp to i8
  %res = icmp ne i8 %msk, 0
  ret i1 %res
}
\end{lstlisting}
}

}{}

\end{document}